\documentclass[11pt,a4paper]{article}
\usepackage[T1]{fontenc}
\usepackage[utf8]{inputenc}
\usepackage{lmodern}
\usepackage[a4paper,margin=25mm]{geometry}
\usepackage{amsmath,amssymb,amsthm}
\usepackage{microtype}
\usepackage{tikz}
\usetikzlibrary{arrows.meta}

\definecolor{figInk}{HTML}{152E42}
\definecolor{figMuted}{HTML}{455F70}
\definecolor{figRule}{HTML}{91A8B5}
\definecolor{figGrey}{HTML}{EFF2F4}
\definecolor{figBlue}{HTML}{1E526E}
\definecolor{figLight}{HTML}{CEE3F0}
\definecolor{figCopper}{HTML}{A34417}
\definecolor{figSand}{HTML}{FFF1E2}
\definecolor{figTeal}{HTML}{09655D}
\definecolor{figMint}{HTML}{E3F3EF}

\tikzset{
  illustration/.style={
    x=1mm,y=-1mm,line cap=round,line join=round,line width=.55pt,
    >={Stealth[length=2mm,width=1.5mm]},
    nodes={font=\normalfont\small,inner sep=0pt,outer sep=0pt,text=figInk}
  },
  paneltitle/.style={font=\normalfont\small\bfseries,text=figInk},
  detail/.style={font=\normalfont\footnotesize,text=figMuted},
  primary/.style={fill=figBlue,text=white},
  secondary/.style={fill=figLight,text=figInk},
  context/.style={fill=figGrey,text=figMuted},
  intervention/.style={draw=figCopper,line width=.95pt},
  confirmed/.style={draw=figTeal,line width=.7pt},
  guide/.style={draw=figRule,line width=.45pt},
  link/.style={draw=figBlue,line width=.65pt,->},
  cut/.style={draw=figMuted,dash pattern=on 1.6pt off 2pt},
  frame/.style={rounded corners=.65mm},
  bracket/.style={rounded corners=1.2mm,line width=.7pt}
}

\usepackage[font=small,labelfont=bf,labelsep=period,singlelinecheck=false,skip=6pt]{caption}
\usepackage[hidelinks,pdfencoding=auto,pdfusetitle]{hyperref}
\usepackage{bookmark}
\hypersetup{pdflang={en-GB},pdfdisplaydoctitle=true,
  pdfsubject={Asymptotic density thresholds, common deadline extensions and periodic trimming schedules}}
\input{glyphtounicode}
\makeatletter
\@for\sizevariant:=big,Big,bigg,Bigg\do{%
  \pdfglyphtounicode{parenleft\sizevariant}{0028}%
  \pdfglyphtounicode{parenright\sizevariant}{0029}%
  \pdfglyphtounicode{floorleft\sizevariant}{230A}%
  \pdfglyphtounicode{floorright\sizevariant}{230B}%
  \pdfglyphtounicode{bracketleft\sizevariant}{005B}%
  \pdfglyphtounicode{bracketright\sizevariant}{005D}%
  \pdfglyphtounicode{braceleft\sizevariant}{007B}%
  \pdfglyphtounicode{braceright\sizevariant}{007D}%
  \pdfglyphtounicode{radical\sizevariant}{221A}}
\makeatother
\pdfglyphtounicode{vextendsingle}{007C}
\pdfglyphtounicode{vextenddouble}{2016}
\pdfglyphtounicode{summationtext}{2211}
\pdfglyphtounicode{summationdisplay}{2211}
\pdfglyphtounicode{integraltext}{222B}
\pdfglyphtounicode{integraldisplay}{222B}
\pdfglyphtounicode{uniondisplay}{22C3}
\pdfglyphtounicode{hatwide}{0302}
\pdfglyphtounicode{tildewide}{0303}
\ifdefined\pdfinfoomitdate\pdfinfoomitdate=1\fi
\ifdefined\pdftrailerid\pdftrailerid{}\fi
\ifdefined\pdfsuppressptexinfo\pdfsuppressptexinfo=15\fi
\allowdisplaybreaks[1]

\newtheorem{theorem}{Theorem}
\newtheorem{lemma}[theorem]{Lemma}
\newcommand{\stephead}[1]{\par\addvspace{3pt plus 1pt minus 1pt}%
  \noindent\textit{#1}\enspace\ignorespaces}

\newcommand{\Z}{\mathbb Z}
\newcommand{\R}{\mathbb R}
\newcommand{\E}{\mathbb E}
\newcommand{\Prob}{\mathbb P}
\newcommand{\ind}{\mathbf 1}

\newcommand{\ii}{\mathrm i}
\newcommand{\eps}{\varepsilon}
\newcommand{\norm}[1]{\lVert #1\rVert}
\newcommand{\T}{\mathbb T}
\newcommand{\dx}{\mathop{}\!d}
\newcommand{\bB}{\mathcal B}
\newcommand{\bT}{\mathcal T}
\newcommand{\bE}{\mathcal E}

\title{Pinwheel density for large minimum periods \texorpdfstring{\\}{}and Bamboo Garden Trimming}
\author{Fabian Fetik}
\date{31 December 2026}

\begin{document}
\maketitle
\begin{abstract}
A pinwheel schedule assigns one task to each day. A task of integer
period $p$ must occur in every block of $p$ days. The density is
the sum of the reciprocal periods. For every fixed $C>0$ and all
sufficiently large integers $m$, some instances with minimum period
$m$ and density below $1-C/m$ admit no schedule.

Let $P_m$ be the infimum of the densities of infeasible instances
with integer periods at least $m$. For lists of integer periods
$p_i\in[m,2m]$ of density at most one, let $J(m)$ be the least
integer $j\ge0$ such that replacing each $p_i$ by $p_i+j$ guarantees
a schedule. We prove
\[
 \frac{\log m}{(\log\log\log m)^2}\ll
 J(m)\asymp m(1-P_m)\ll(\log m)^3 .
\]
The comparison also holds for the real-period density threshold. For the lower bound
we count visits in overlapping windows. For the upper bound we
vary the phases of periodic visits.

In discrete Bamboo Garden Trimming we cut one bamboo per day to
minimize the greatest height reached before cutting. For positive
rational growth rates summing to one, each at most $1/m$, the
supremum of the optimal height is $1+\Theta(J(m)/m)$. For rational
inputs we give a deterministic polynomial-time algorithm with
approximation ratio \mbox{$1+O(x\log^3(2/x))=1+o(\sqrt x)$} as the
largest share $x$ of total growth tends to zero.
\end{abstract}

\section{Introduction}\label{sec:intro}

A pinwheel schedule visits one label each day. We call the period $p_i$
of label $i$ its deadline. Every block of $p_i$ days must contain a
visit to $i$. For a nonempty list of $n$ positive integer deadlines, the density
$\rho=\sum_{i=1}^n 1/p_i$ cannot exceed one in a feasible schedule,
since label $i$ needs at least $\lfloor d/p_i\rfloor$ visits in $d$ days.
A rotation of $m$ labels with deadline $m$ attains equality.

In Kawamura's example,
one label keeps deadline $m$ and the other $m-1$ labels get
deadline $m+1$, where $m\ge2$. The new density is
\[
 c(m)=\frac1m+\frac{m-1}{m+1}=1-\frac{m-1}{m(m+1)}.
\]
There is still no room for even one visit to an extra label in the
interior of a schedule. Such a visit would lie between two successive
visits to the first label, at distance at most $m$ from each other.
A window of $m+1$ days containing both would have to contain the
extra visit and all $m-1$ other labels as well.

As the deadline of the extra label grows, the density of this
infeasible list approaches $c(m)$ from above.
Kawamura conjectured that $c(m)$ suffices at minimum deadline $m$
\cite[Conjecture~1]{kawamura25}, \cite[Conjecture~8]{kawamura}. Arisan proved the formula at
four and five and refuted it at every $m\ge6$
\cite[Theorems~1.2--1.4]{arisan}. In his examples the density falls
short of one by an amount of order $1/m$. Whether the same holds
for the threshold remained open \cite[Section~4]{arisan}.

We show that the deficit at the threshold, measured in units of $1/m$, tends
to infinity. Its order is determined by the number of days we must
add to every deadline to guarantee a schedule for all lists of
density at most one with deadlines in $[m,2m]$.

\subsection{Four measures of the loss}\label{sec:quantities}

All lists are finite and nonempty, with a distinct label for each
entry. We index pinwheel schedules by $\Z$. A schedule starting on day one
also suffices. Translate days tending to infinity to the origin and
take a subsequence eventually constant on each finite interval.
Every required window survives in the limit.

\stephead{Density.}
For each positive integer $m$ let $P_m$ be the infimum of $\rho$
over infeasible integer lists with all $p_i\ge m$. It is also the
supremum of all $b$ for which every integer list with all $p_i\ge m$
and $\rho\le b$ is feasible. We need no assumption on feasibility
at the infimum.

For positive real rates $r_i\le1/m$, require at least
$\lfloor d r_i\rfloor$ visits to $i$ in every interval of $d$
consecutive days, for every positive integer $d$. This is equivalent
to requiring $k$ visits in every $\lceil k/r_i\rceil$ consecutive
days for every positive integer $k$ \cite{fmo}. Let $\rho_m$ be the
infimum of $\sum_i r_i$ over infeasible lists of these rates.
For $r_i=1/p_i$ with $p_i$ integral, the quota for $d=p_i$ is
the deadline condition, and disjoint blocks of $p_i$ days give
all other quotas. Thus $\rho_m\le P_m$.

\stephead{Extra days.}
Let $J(m)$ be the least integer $j\ge0$ such that the deadlines
$p_i+j$ admit a cyclic schedule for every integer list in $[m,2m]$
of density at most one. There are at most $2m$ labels, so rotation
gives $J(m)\le m$.

\stephead{Trimming.}
In discrete Bamboo Garden Trimming, the bamboos start at height
zero. Each day they grow by $h_1,\ldots,h_n>0$, we measure the
greatest height, and then we cut one bamboo to zero. The cost
is the supremum of the measured heights. Write $\mathrm{OPT}$
for the infimum over schedules, $H=\sum_i h_i$ for total daily
growth and $h_{\max}=\max_i h_i$. We have $\mathrm{OPT}\ge H$,
as shown in Section~\ref{sec:recover}. For $0<x\le1$ let
$G(x)$ be the supremum of $\mathrm{OPT}$ over positive rational
increments with $H=1$ and $h_{\max}\le x$.

\begin{theorem}\label{thm:main}
There are constants $c,C>0$ such that for all large integers $m$,
\[
 c\,\frac{\log m}{(\log\log\log m)^2}\le J(m)\le C(\log m)^3 .
\]
For each such $m$ we have
\[
 \frac{J(m)}{2}-1\le A\le J(m)+3
 \quad\text{for each }\;
 A\in\bigl\{m(1-P_m),\ m(1-\rho_m),\ m(G(1/m)-1)\bigr\}.
\]
\end{theorem}

Both density deficits are $m^{-1+o(1)}$ and eventually exceed
every fixed multiple of $1/m$. Even in $[m,m+\lfloor\sqrt m\rfloor]$,
some lists of density below one require at least
$c'\log m/(\log\log\log m)^2$ extra days for an absolute $c'>0$
(Theorem~\ref{thm:garden-low}).

For $x=h_{\max}/H$, Theorem~\ref{thm:gu-garden} gives a schedule of
period $O(n/x^2)$ and cost $Z$ with
\[
 Z/\mathrm{OPT}\le Z/H\le 1+O\bigl(x\log^3(2/x)\bigr).
\]
For rational inputs the construction is deterministic and takes
polynomial bit time. A table of one period gives constant time per
cut on a word RAM. For real inputs only the initial comparisons
need the original values.

\subsection{Earlier bounds}\label{sec:previous}

For integer periods Kawamura \cite[Theorem~1]{kawamura} proved
that $5/6$ suffices. The opening example at $m=2$ shows sharpness.
For real periods, Fujiwara, Gutowski, Ouchi
and Wolff \cite[Theorems~3--5]{fgow} proved the sharp bounds
$5/6$ in general, $17/20$ for periods at least four and $13/15$
for periods at least five.

For large $m$, the density bound of Kawamura, Kobayashi and Kusano \cite{kkk},
as stated for real periods in \cite[Theorem~5]{fmo} and for integer
periods in \cite[Lemma~A.3]{km}, gives
\[
 1-P_m\le 1-\rho_m
 \le \frac{1+\log 2}{1+\sqrt m}+\frac{3}{2m}.
\]
Thus $J(m)=O(\sqrt m)$. Adding $u$ days to each deadline in $[m,2m]$
multiplies the density by at most $2m/(2m+u)$, so
$u=\lceil 6\sqrt m\rceil$ suffices for large $m$. Arisan's second
family gives $1-P_m\ge 7/(6m)-O(1/m^2)$ \cite[Section~4]{arisan}.
Mishra, Rho and Kleinberg \cite[Section~1.2]{mrk} attribute the
asymptotic conjecture to \cite{kkk}. In Arisan's formulation
\cite{arisan}, $G(m)$ is our $P_m$.

G\k{a}sieniec et al.\ \cite[Sections~3--4]{bgt} used pinwheel schedules
for trimming and derived $P_m\ge1-3/\sqrt m$ from their trimming
algorithm. They asked whether its approximation ratio of $1+3\sqrt x$
can be improved to $1+O(x)$ or at least $1+o(\sqrt x)$
\cite[Theorem~1 and Section~7]{bgt}. Theorem~\ref{thm:gu-garden}
achieves the latter with constant time per cut on a word RAM.
Our polynomial bound on preprocessing time has high degree.
Kleinberg and Mishra's scheme \cite[Section~3]{km} allows a fixed
relative error in pinwheel deadlines. Its time bound grows as a tower
in the reciprocal error and gives no polynomial bound in $n$ for our
vanishing tolerance.

Kempe, Schulman and Tamuz \cite[Algorithm~3]{kst} give each label an
independent random phase, space its visits evenly on a circle and match
the visits to time slots. For prescribed limiting frequencies, Frisch,
Hann-Caruthers and Vahidi Ferdowsi \cite[Theorem~1.3]{fhv} show that
each label's ratio of longest to shortest gap can tend to one as the
largest frequency tends to zero. Here the frequencies can vary and we
control the longest gaps directly.

All logarithms without an indicated base are natural. We use
$\lesssim$ and $\ll$ for inequalities up to a constant factor,
and $\asymp$ for two such inequalities in opposite directions.

\section{From extra days to density and height}\label{sec:consequences}

Write $j=J(m)$. Give the extra label in the opening example
deadline $2m$. For $m\ge3$ this infeasible list has density
$c(m)+1/(2m)\le1$. Adding one day to each deadline allows a rotation through all
$m+1$ labels. Hence $j\ge1$. Section~\ref{sec:previous} gives $j=O(\sqrt m)$.

\subsection{Recovering the extra days}\label{sec:recover}

In any cyclic schedule on at least two labels, erase all days
assigned to one label with the shortest deadline. After a visit to any
other label of deadline $p$, the next $p$ days of the original
schedule contain both a return to that label and a day we erase.
The return is among the first $p-1$ surviving days.

Suppose $1/(2m)\le u_i\le1/m$ and $\sum_i u_i\le1-(j+1)/m$.
Give the labels deadlines $p_i=\lceil 1/u_i\rceil$ and add $j+1$
auxiliary labels of deadline $m$. All deadlines lie in $[m,2m]$
and the density is at most $\sum_i u_i+(j+1)/m\le1$.
By definition of $j$, adding $j$ days to every deadline gives
a cyclic schedule. Erase the auxiliary labels one at a time,
reducing every surviving deadline by one after each erasure.
The remaining auxiliary labels still have the shortest deadline.
The largest distance $\gamma_i$ between successive visits to $i$,
including the gap
across the end of the word, now satisfies
\[
 \gamma_i\le(p_i+j)-(j+1)=p_i-1<1/u_i .
\]
The first $j$ erasures recover the extra days. The last accounts
for rounding up the deadlines.

\stephead{Smaller rates.}
For large $m$ let $q=1-(j+2)/m>0$. Take rates $0<r_i\le1/m$
of total $D_0\le q$. Fold as in \cite[Lemmas~4--5]{kawamura}.
While at least two rates lie below $1/(2m)$, replace the two smallest
$a\le b$ by a parent of rate $2b$. The total rises by $b-a$ and
the minimum by at least $b-a$. Raise any last rate below $1/(2m)$
to $1/(2m)$. Again the total minus the minimum does not increase.
The resulting roots have rates $u_i\in[1/(2m),1/m]$ and total
$U\le D_0+1/m\le1-(j+1)/m$. They therefore admit a cycle with
$u_i\gamma_i\le1$.

Alternate the children at successive visits to their parent.
Each child gap spans two parent gaps and the child rate is at most half the parent rate, so
the largest weighted gap cannot increase. For maximum leaf depth
$h_*$, repeat the root word $2^{h_*}$ times before splitting.
Each node at depth $h$ receives $2^{h_*-h}$ times its root's
original count. This is even at every internal node, so all
alternations close. Restoring any raised rate only helps.
Thus $r_i\gamma_i\le1$ for every original label.

\stephead{Density and height.}
Every block of $p_i=\lfloor1/r_i\rfloor$ days contains a visit to
$i$. Counting disjoint blocks gives at least
$\lfloor d/p_i\rfloor\ge\lfloor d r_i\rfloor$ visits in any $d$
consecutive days. Hence $\rho_m\ge q$.

In a cyclic trimming schedule bamboo $i$ reaches its greatest
height $h_i\gamma_i$ at the end of a longest gap \cite[proof of Lemma~1]{bgt}.
Its first wait is no longer than this gap. For a garden in the
definition of $G(1/m)$ put $r_i=q h_i$. Then $q h_i\gamma_i\le1$,
so $G(1/m)\le1/q$. Any schedule of finite cost $Z$ makes at least
$th_i/Z-1$ cuts of $i$ in $t$ days, since the unfinished growth
interval also contributes at most $Z$. Summing and letting
$t$ tend to infinity gives $\mathrm{OPT}\ge H$.

\subsection{A list that needs all the extra days}\label{sec:necessary}

By minimality of $j$, some integer list in $[m,2m]$ of density at
most one admits no cycle after adding $j-1$ days. It admits no
schedule at all with those deadlines. Once every label has appeared,
the vector of times since the last visits takes finitely many values.
Between two equal states every label recurs and we can repeat the intervening word
\cite[Theorem~2.1]{holte}. The extended deadlines are at least
$m$ and their density satisfies
\[
 \sum_i\frac{1}{p_i+j-1}\le\frac{2m}{2m+j-1}\sum_i\frac{1}{p_i}
 \le\frac{2m}{2m+j-1}.
\]
Thus $m(1-P_m)\ge m(j-1)/(2m+j-1)$. For the corresponding
height bound, count the growth on the day after a missed interval.

\begin{lemma}\label{lem:height}
Let an integer list of density at most one have minimum $a$ and
maximum $M>a$. Suppose it is infeasible even after adding an
integer $u\ge0$ to every deadline. There are positive rational
increments of sum one, minimum $1/M$ and maximum $1/a$ for which
\[
 \mathrm{OPT}\ge 1+\frac{u+1}{M}.
\]
\end{lemma}

\begin{proof}
The list has $n>a$ labels, since otherwise rotation would work.
Start with $h_i=1/p_i$ and keep one entry $1/M$ fixed. The remaining
entries could sum to $(n-1)/a\ge1$ if all were raised to $1/a$.
Raise them one at a time up to this cap, stopping when the total
reaches one. The entries stay rational and both extremes are preserved.

In any cutting schedule some bamboo $i$ goes uncut for $p_i+u$
consecutive days. Otherwise the cuts would serve all the extended
deadlines. On the following day it grows once more before the cut,
so its height is at least
\[
 (p_i+u+1)h_i\ge 1+\frac{u+1}{p_i}\ge 1+\frac{u+1}{M}.
\]
This holds even if the missed interval starts on day one.
\end{proof}

The original deadlines cannot all be equal, since then rotation
would work. Lemma~\ref{lem:height} with $u=j-1$, $a\ge m$ and
$M\le2m$ gives $m(G(1/m)-1)\ge j/2$.

\begin{proof}[Proof of Theorem~\ref{thm:main}]
Combining the two directions gives
\[
 \frac{m(j-1)}{2m+j-1}\le m(1-P_m)\le m(1-\rho_m)\le j+2,
 \qquad
 \frac j2\le m(G(1/m)-1)\le\frac{j+2}{q}.
\]
For $j\ge2$ the leftmost term is at least $j/6$ since $j\le m$.
For $j=1$ use $m(1-P_m)\ge m(1-c(m))=(m-1)/(m+1)$ from
Section~\ref{sec:intro}. As $q\to1$, all four quantities have the same order.

It remains to bound $j$. Theorem~\ref{thm:garden-low} with $W=m$
gives $j\gg\log m/(\log\log\log m)^2$. Theorem~\ref{thm:gu-band}
with $u_i=1/p_i$ gives $j=O(\log^3 m)$.
Since $j^2/m=o(1)$, the leftmost bound is $(j-1)/2-o(1)$
and the rightmost bound is $j+2+o(1)$. This proves the theorem.
\end{proof}

As a window moves, a gain of one visit to a label costs a visit to
another. In Section~\ref{sec:garden-low} we force fluctuations that
the other labels cannot offset. In Section~\ref{sec:gu-band} we place
visits on a circle and adjust their phases in pairs to cancel the
low Fourier modes of the counting error.

\section{A lower bound for a narrow range of deadlines}\label{sec:garden-low}

The construction depends on the width $W$ of the interval of
deadlines. It works even when $W$ grows arbitrarily slowly
compared with the minimum deadline $m$.

\begin{theorem}\label{thm:garden-low}
There is an absolute $c>0$ such that for every sufficiently large
integer $W$ and every integer $m\ge W$ there is a list of integer
deadlines with minimum $m$, maximum $m+W$ and density $\rho$
that remains infeasible after adding $u$ days to each deadline,
where $u$ is an integer satisfying
\[
 u\ge c\,\frac{\log W}{(\log\log\log W)^2},\qquad
 \frac{u}{2m}\le 1-\rho\le \frac{2u}{m}.
\]
\end{theorem}

Taking $W=m$ gives the lower bound for $J(m)$ in Theorem~\ref{thm:main}.
Now take $W=\lfloor\sqrt m\rfloor$. The lower bound has the same
order since $\log W\sim(\log m)/2$, yet the ratio of the longest
to the shortest deadline tends to one. Moreover, all but a vanishing
fraction of the labels have the longest deadline.

\subsection{Two windows ending on the same day}

Suppose a label occurs every eight days starting on day one.
It occurs twice on days $1$ to $10$ and once on days $2$ to $11$.
In both windows the last eight days contain exactly one visit. All
the variation comes from the first two days. The visit lost when the
window moves must be offset by a gain among the other labels.

\begin{figure}[!htb]
\centering
\begin{tikzpicture}[illustration]
  % Each column is a fixed day. A disc is a visit even outside the frame.
  \node[paneltitle] at (-9,19) {Day};
  \foreach \d in {1,...,11}
    \node[detail] at (9*\d-4.5,19) {$\d$};
  \fill[figBlue] (116.3,34.6) circle (1.6);
  \node[anchor=west] at (119.3,34.6) {visit};
  \node[paneltitle] at (121,3.4) {\mbox{One label \normalfont\small ($p=1$)}};
  \foreach \t/\shiftday/\y/\v/\side in {10/0/12/1/-1,11/9/26/0/1}{
    \begin{scope}[shift={(0,\y)}]
      \node at (-9,0) {$\tau=\t$};
      \path[context] (0,-4) rectangle (99,4);
      \fill[white] (\shiftday,-4) rectangle ++(18,8);
      \path[secondary] (\shiftday+18,-4) rectangle ++(72,8);
      \foreach \j in {1,3,4,...,9}
        \draw[guide] (\shiftday+9*\j,-4) -- ++(0,8);
      \draw[figInk] (\shiftday,-4) rectangle ++(90,8);
      \draw[cut] (\shiftday+18,-4) -- ++(0,8);
      \foreach \x in {4.5,76.5} \fill[figBlue] (\x,0) circle (1.6);
      \foreach \a/\b/\labeltext in {0/18/{A=2},18/90/{B-A=8}}{
        \draw[guide] (\shiftday+\a+.5,\side*4.9) -- ++(0,\side*1)
          -- (\shiftday+\b-.5,\side*5.9) -- ++(0,-\side*1);
        \node at (\shiftday+.5*\a+.5*\b,\side*8.6) {$\labeltext$};
      }
      \node at (110,0) {$E=0$};
      \node at (132,0) {$F=V=\v$};
    \end{scope}
  }
  \draw[intervention] (4.5,12) circle (2.65);
\end{tikzpicture}%
\caption{In each row the frame and its shaded part are the two windows
ending on day $\tau$. Day 9 stays in both. The circled visit drops out
of the longer window, so $V$ falls from one to zero.}
\label{fig:windows}
\end{figure}
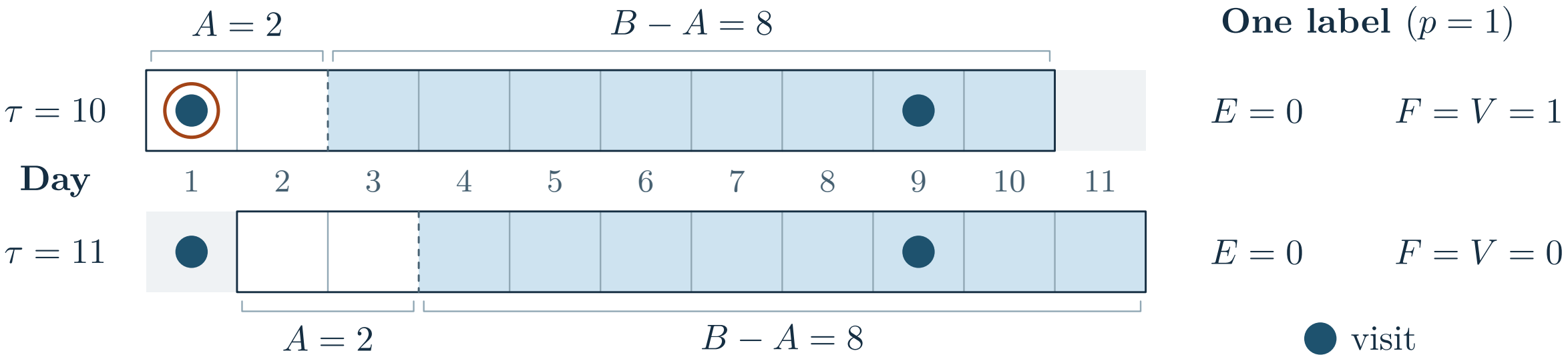

More generally, suppose that $B$ is the longest extended deadline.
Group the labels by their extended deadline $B-A$. For a group of
$p$ labels let $S$ indicate a visit to the group, and write
$W_h S(\tau)=\sum_{j=0}^{h-1}S(\tau-j)$. The two surpluses and their
difference are
\begin{equation}\label{eq:gl-windows}
 E=W_{B-A}S-p,\qquad F=W_BS-p,\qquad V=F-E .
\end{equation}
In a valid schedule $E\ge0$ and $F=E+V\ge E$. In Figure~\ref{fig:windows},
$E=0$ and $F=V$. In general
each visit contributes to $V$ on an interval of $A$ days. Across groups
$\sum F=B-\sum p$ is constant, whereas the density bounds the sum of
the \emph{means} of the $E$'s. This difference is the source of the
obstruction.

The price of using many scales is interference. In frequency space
a group with deadline $B-A$ gives the line $\omega=A\xi$ modulo one.
Even lines with very different slopes can meet.
We shall count visits for whole intervals of slopes before trying to
separate individual groups. These counts let us estimate the effect
of a larger scale on the smaller ones. Suppose we want to fit $n$ scales
into width $W$. If each step required a factor $n^{100}$, we could
fit only $O(\log W/\log\log W)$ scales.
Below we pay for such a jump only once per block. Each extra scale
then contributes to the number of days the list can withstand.

\subsection{The list of deadlines}\label{sec:gl-list}

Index the $n$ scales by $i$. Write
\[
 L=\log n,\quad \Lambda=(\log L)^2,\quad
 g=C_0\Lambda,\quad t=1+\lfloor L/g\rfloor .
\]
A factor denoted by $\mathcal P$ may change from line to line and is
at most $\exp(O(\Lambda))$, uniformly in the large constant $C_0$.
Put $b$ equal to the first power of two at least $n^{100}$. Divide
the scales in order into blocks of $t$, allowing a shorter last block.
Start at $d_1=b$, multiplying by 4096 within a block and by $b$ at
each block boundary. Thus $\log(bd_n)=O(L+n+nL/t)$ and $bd_n\le W$
if we take
\[
 n=\left\lfloor c_0\frac{\log W}{(\log\log\log W)^2}\right\rfloor
\]
with $c_0$ sufficiently small after $C_0$.

At position $s_i$ in a block, starting at zero, let $k_i$ be the
largest power of two at most $\exp(8L-s_i g)$. At scale $d_i$ we use
the centres $a_\ell$ of the $k_i$ equal cells of $[1,2]$, omitting
at most a tenth as specified below. In particular
$n^7/2\le k_i\le n^8$, and $k_j/k_i\le 2e^{-(j-i)g}$ for $j>i$
in the same block. Write $M=m+W$. For each retained direction take
\[
 A=a_\ell d_i,\qquad
 \lfloor\delta M/A\rfloor\ \text{labels of deadline }M-A ,
\]
where $\delta>0$ is a small absolute constant. The offsets are
distinct integers since $2k_i$ divides $b$. Each population is positive,
and these groups have total density $O(n^9/b)$.
Add as many labels of deadline $M$ as density one permits. This gives
$(1-o(1))M$ such labels and leaves a deficit $\zeta/M$, $0\le\zeta<1$.
Fix a small $\sigma>0$ and put
$C_*=\sigma n$, $u=\lfloor C_*/20\rfloor$ and $B=M+u$.
Delete $u+3$ of the added labels and shorten one further deadline from
$M$ to $m$. Both endpoints occur and $M(1-\rho)=u+3+\zeta-W/m$.
Since $m\le M\le2m$ and $u\ge4$ eventually, this gives both density inequalities.
The fraction of labels of deadline $M$ still tends to one, since
density at most one allows at most $M$ labels. Restoring the
shortened deadline to $M$ can only help service.
\stephead{A putative cycle.}
Suppose the restored list has a schedule after adding $u$ days.
We may take it periodic, as in Section~\ref{sec:necessary}. Write $\Prob$, $\E$
and bars for probability and mean on the resulting finite cycle.
All windows count visits across turns of the cycle, including all
repetitions.

Use the counts in \eqref{eq:gl-windows} for all groups, indexing the group of
offset zero by $0$. Summing over all groups gives
\begin{equation}\label{eq:gl-cost}
 \sum F=K:=B-\sum p=O(n^9),\qquad
 1+\sum\overline E\le C_*,\qquad
 \overline V_{i\ell}=\delta+o(1)
\end{equation}
uniformly in $m$ and the groups with positive offset.
Indeed $\sum S=1$, and multiplying the restored density by $M$ gives
$K=2u+3+\zeta+\sum pA/(M-A)$. Each summand is bounded.
Extending all deadlines reduces the density by at most $u/m$, whence
\[
 \sum\frac{\overline E}{B-A}
 =1-\sum\frac{p}{B-A}\le\frac{u+4}M+\frac um .
\]
Since $B\le 2m+u$ and $u=o(m)$, multiplying by $B$ gives the
second assertion. For the third use
$\overline V=A\overline S=A(p+\overline E)/(B-A)$ and
$A/M\le2/b$. Both rounding and the contribution of $\overline E$
cost $O((1+C_*)/b)$.

Let $e_i=\sum_\ell\overline E_{i\ell}$, with all arrays zero on
omitted cells. Take a block in which the $e_i$ average at most $\sigma$, so each
$e_i\le L^3$ there. We work backwards through this block. At any
one scale write $d=d_i$, $k=k_i$. A packet of size $\mu$ is a
dyadic interval of $\mu$ consecutive cells. Subscripts on $F,E,V,S$
can indicate sums over such packets. Starting from the constant total in
\eqref{eq:gl-cost}, we shall bound a sum of squares over the $k$
cells. We use this estimate twice.
\begin{itemize}
\item At each scale the estimate shows that large local visit counts in
packets are rare. This lets us pass to the preceding scale.
\item At a scale with $e_i\le\sigma$, the smoothed values of $F$
deviate from their means by a fixed amount on a positive fraction of
all cell and day pairs. This contradicts the bound.
\end{itemize}

\subsection{Directions with few missing digits}\label{sec:gl-digits}

Arrange the days $\tau+x+By$ in rows indexed by $y$. A step along
a row advances one day and a step to the next row advances $B$ days.
In Section~\ref{sec:gl-errors} we may have to discard a few rows.
The next lemma lets us choose the directions in advance so that
no such set of rows can carry the entire squared norm.

Write $e(x)=\exp(2\pi\ii x)$ and represent $\T=\R/\Z$ by
$[-1/2,1/2)$.

\begin{lemma}\label{lem:gl-digit}
Suppose $H$ is a sufficiently large power of two,
$\log H\le L'\le H^{1/10}$, $\eps=1/L'$ and $D=\lceil (L')^{10}\rceil$.
For $t_0\in\{1,-1/2\}$ the grid $t_0+(j+1/2)/H$, $0\le j<H$,
has a subset $\bT$ of size at least $H(1-C\eps)$ in
$[t_0+2\eps,t_0+1-2\eps]$ with the following property.
For every integer $Y'\ge2$ and $1/600\le|\alpha|\le1/5$, suppose
$g\in\ell^2(\Z)$ has Fourier support in the union over $t\in\bT$ of
\begin{equation}\label{eq:gl-strips}
 |Y'\omega'-\alpha t|\le (1-\eps/2)|\alpha|/(2H).
\end{equation}
For every set $\bE$ of at most $HY'/\sqrt D$ integers,
\[
 \sum_{y\in\bE}|g(y)|^2\le(1-\eps/2)\sum_y|g(y)|^2 .
\]
\end{lemma}

\begin{proof}
The adjoint reverses the order of row restriction and frequency
projection, so we can test the projection on unit vectors supported
on $\bE$.
On changing variables $\tau=Y'\omega'$ the integral to bound is
that of $|f|^2$ on the selected intervals, with
\[
 f(\tau)=(Y')^{-1/2}\sum_{y\in\bE}c_y e(-y\tau/Y'),\qquad
 \sum_y|c_y|^2=1 .
\]
Even the full set of intervals is disjoint and contained in $[-1,1]$
in this variable, and $\int_{-1}^1|f|^2\le1$ by Plancherel since
$Y'\ge2$. By Cauchy--Schwarz the sum of coefficient moduli is at most $\sqrt h$
where $h=H/\sqrt D$. In particular $1\le h\le H$ for large $H$.

\stephead{Tests for large values.}
For fixed $\alpha$ and $v$, the vector
$u_j=f(\alpha(t_0+(j+1/2)/H)+v/H)$ is a sum of characters of $j$ with
coefficient moduli summing to at most $\sqrt h$. We allow arbitrary
real frequencies and complex coefficients with this bound.
For each dyadic level $1\le l\le\sqrt h$ there is a family of at most
$\exp(C h l^{-2}{L'}^2)$ sets such that every such vector has a test
$T$ in the family with
\[
 \{j:|u_j|\ge l\}\ \subseteq T\ \subseteq\ \{j:4|u_j|\ge l\}.
\]
We use Maurey's empirical method as in
\cite[proof of Lemma~3.6]{gardenRV}, with separate approximations
at several levels as in \cite[Section~3]{gardenHR}. Express $u/\sqrt h$ as the expectation
of either zero or a vector $e(\theta j+\varphi)$ using the
normalized coefficient moduli as probabilities.
Take $r=\lceil C_1 h l^{-2}{L'}\rceil$ independent samples.
The rescaled average approximates every entry within $l/8$ for
some choice of samples. In fact for a real variable in $[-1,1]$
the second derivative of the log moment generating function is a
tilted variance at most one. Exponential Markov then bounds the
two-sided deviation of a sample average by $2\exp(-r t^2/2)$
at threshold $t$. Use $t=l/(16\sqrt h)$ for each real and imaginary
part and sum the failure probabilities over the $H$ entries.
Rounding both phases modulo one to mesh $H^{-2}$ adds
$O(\sqrt h/H)\le l/8$ to the uniform error. The list of rounded
averages has size at most $(1+H^4)^r$. Threshold their rescaled
moduli at $l/2$ to obtain the asserted tests.

\stephead{Count the omitted digits.}
Let $b_0$ be the largest power of two at most $L'/512$. It divides
$H$, and $\beta=1/b_0$ satisfies $512\eps\le\beta<1024\eps$.
From each consecutive block of $b_0$ indices omit one uniformly and
independently. Write $S$ for the omitted set. For each test $T$,
\[
 \E\exp(-|S\cap T|)
 =\prod_{\text{blocks }I}\big(1-(1-e^{-1})\beta|I\cap T|\big)
 \le\exp(-\beta |T|/2),
\]
where $e^{-1}=\exp(-1)$. By Markov's inequality and a union bound,
one $S$ satisfies simultaneously
\[
 |S\cap T|\ge(\beta/2)|T|-C_2 h l^{-2} {L'}^2 .
\]
Indeed at each level the failure probability is at most
$\exp(-(C_2-C)h l^{-2}{L'}^2)$ and there are $O({L'})$ levels.

Thus for every allowed vector the count of omitted entries with
$4|u_j|\ge l$ is at least $\beta/2$ times the full count at $l$,
less the displayed error. Multiply by $l^2$ and add. For
$0\le x\le\sqrt h$ the sum of the squared levels through $x$ is
at least $(x^2-1)/4$, and that through $4x$ is at most $32x^2$.
Consequently
\[
 \frac\beta8\left(\sum_{j<H}|u_j|^2-H\right)
 \le 32\sum_{j\in S}|u_j|^2+O(h{L'}^3).
\]
Integrate over $|v|\le(1-\eps/2)|\alpha|/2$ with measure $\dx v/H$.
The total length is at most $1/5$, so the full and omitted integrals
satisfy $(\beta/8)(I-1/5)\le32 I_S+O({L'}^{-2})$. Since $I\le1$,
we obtain $I-I_S\le1-\beta/320+O({L'}^{-2})
\le1-\eps/2$. Trimming the two ends to the stated interval can
only decrease this integral. It removes at most $4\eps H+2$ further
points. All choices work for every set of rows at once.
\end{proof}

\stephead{Reading the grid at different resolutions.}
Write $k=2^p$ locally. Each test reads $a$ binary places, ending at
$2^a$ packets of $\mu=k/2^a$ cells. For example, resolving three places partitions the grid into eight packets. For the individual test take
$a=p$ and a large fixed integer $X_0$ as the minimum digit length
$u_0$. For packet tests take
\[
 u_0=\lceil100\log_2 L\rceil,\qquad
 40u_0\le a\le p-\lceil12\log_2 L\rceil .
\]
With $r$ places remaining, while $r\ge40u_0$ read $\lfloor r/20\rfloor$
places as one digit. Split the final $38u_0\le r<40u_0$ into twenty
nearly equal nonincreasing lengths. Thus the successive resolutions
$H_j$ (two to the digit length) are nonincreasing, $H_j\le n^{2/5}$
and there are $s=O(\log L)$ of them. Set
\[
 P_0=1,\quad P_j=P_{j-1}H_j,\quad
 L_j=\begin{cases}\log H_j&\text{individual},\\ L^6&\text{packet},\end{cases}
 \quad\eps_j=1/L_j,\quad D_j=\lceil L_j^{10}\rceil .
\]
Each prefix $v$ of length $j-1$ has $H_j$ children with centres
$a_{vt}=a_v+t/P_{j-1}$, using the lemma's grid with $t_0=1$
at the root $a_\varnothing=0$ and $t_0=-1/2$ thereafter.
Omit all cells whose digit is disallowed at any stage in any test.
For each packet test also delete points within $2\eps_s/P_s$ of
either endpoint of their final interval. This costs a fraction
$O(L^{-6}+1/\mu)$ per packet test. Over all tests the total loss
is $O(1/X_0)+O(L\log L/L^6)$, since the individual digit lengths
grow geometrically backwards except for the last twenty. Retain all
formal children with zero inputs on omissions.

At a prefix $v$ of length $j>0$, use a smooth cutoff $\chi_v$ in slope
$u$, one for $P_j|u-a_v|\le1/2-\eps_j$ and zero from $1/2-\eps_j/2$
onwards, with a fixed transition rescaled to fit. Put
$\chi_\varnothing=1$. The active children have disjoint supports
inside the parent plateau by the trimming and $1/H_j\le\eps_j$.
Each surviving slope is inside each of its plateaux with margin
at least $\eps_j/(2P_j)$, by the next digit's trimming or the final
choice of cells. All shears $a_v d$ are integral.
The different trees read the same grid. Their digit lengths need not agree. We shall use only the nesting
of the dyadic intervals themselves.

\subsection{Estimates uniform in the period}\label{sec:gl-lattice}

To shift a window a day at a time and by the full length $B$,
lift a cycle function $g$ to $g(\tau+x+By)$ on $\Z^2$. We will
also change coordinates to $X=x+A'y$ for integers $A'$, so that
the argument becomes $\tau+X+(B-A')y$. The next estimates apply
to all these lifts.

Use counting measure on $\Z^2$ and normalized counting measure
on cycles. A convolution with kernel $K$ on the lattice has symbol
$\sum_{x,y}K(x,y)e(-x\xi-y\omega')$. On a cycle and for an integer
$c$ it acts by
\[
 g(\tau)\longmapsto \sum_{x,y} K(x,y)\,g(\tau-x-cy).
\]
Its symbol is sampled at $(\xi,c\xi\bmod 1)$.
A centred box average uses arguments $\tau+x+cy$. All boxes count
lattice sites before projection, including repeated dates.

\begin{lemma}\label{lem:gl-weak}
Fix a power of two $d'\ge1$ and let $Y'$ run through finitely many
distinct powers of two at least one. Put $N=d'Y'$. Let the symbols of $T_{Y'}$ be smooth functions
of $(N\xi,Y'\omega')$ supported in the fixed annulus
$1/300\le |(N\xi,Y'\omega')|\le 1/3$. Assume their derivatives
through order six in the scaled variables, including order zero,
are at most $J$. Let $M_{Y'}$ average on the centred box of radii $LN,LY'$, with
$L\ge1$. On the lattice and on cycles with a common projection $c$, each of
\[
 \left|\sum_{Y'}T_{Y'}g\right|,\qquad
 \left(\sum_{Y'}M_{Y'}|T_{Y'}g|^2\right)^{1/2}
\]
exceeds $\lambda>0$ on a set of measure at most
$CJL^2\|g\|_1/\lambda$. For the first expression one can take $L=1$.
The maximal average of $|g|$ on any finite nested family of centred boxes
has the same bound with $JL^2$ replaced by one.
\end{lemma}

\begin{proof}
For the maximal average, start with a finite family of boxes on
which the average of $|g|$ exceeds $\lambda$.
Select boxes in decreasing order of size, skipping any that meet
a box already selected. The selected boxes are disjoint, so their
total area is at most $\|g\|_1/\lambda$. Tripling their radii
covers every skipped box and increases the area by at most a
constant factor. For the other two operators, Plancherel and
bounded overlap of the annuli give an
$L^2$ bound $O(J)$. For the second, use also that averaging preserves
the sum of squares.

Write $r(z)=\max(|X|/d',|y|)$ for $z=(X,y)$. Integration by parts
in the larger scaled displacement gives
\begin{equation}\label{eq:gl-kernel}
 |K_{Y'}(z)|\lesssim \frac{J}{NY'}(1+r(z)/Y')^{-6}.
\end{equation}
A unit difference in either direction has the additional factor
$1/N$ or $1/Y'$, by differentiating the rescaled symbol including
the factor $e(\xi)-1$ or $e(\omega')-1$. With any fixed higher
smoothness the corresponding decay exponent holds. These coefficient
bounds also hold on a compact support containing zero. Bounded
overlap is needed for the $L^2$ estimate.

Regard the second operator as the norm of
a vector, with kernel entries $K_{Y'}(z+h)/\sqrt{|Q_{Y'}|}$ for
$h$ in the averaging box $Q_{Y'}$. At a single scale the Euclidean
norm is bounded by the largest absolute kernel value before division
by $\sqrt{|Q_{Y'}|}$. Since $r(h)\le LY'$, this gives the bound
$CJ(NY')^{-1}(1+r(z)/(LY'))^{-6}$, with the same gains for unit
differences as before.

For a shift of radius $a>0$, sum the norm of the kernel difference
over $r(z)>4La$. Telescoping along the two coordinates costs
$O(JL^2a/Y')$ at one scale, since summing the enlarged decay
profile costs $O(L^2NY')$. If $Y'<a$, sum the two kernels
separately. Beyond radius $2La$, summing on doubling shells costs
$O(JL^2(Y'/a)^4)$, as a ball of radius $t\ge1$ has $O(d't^2)$
points. Both ranges sum geometrically to $O(JL^2)$.
The original kernels give the scalar estimate with $L=1$.

For $J>0$ decompose a finitely supported $g$ on maximal dyadic
rectangles of average modulus greater than $\lambda/J$, with side
lengths $\max(1,d'2^j),\max(1,2^j)$, $j\in\Z$. Use aligned
partitions down to singletons. A parent has at most four times
the area. Replacing $g$ on each rectangle by its average gives
squared norm at most $4\lambda\norm g_1/J$. The $L^2$ bound
controls its contribution at threshold $\lambda/2$.
Remove the balls of radius $8L2^j$ about the lower corners.
Their total area is $O(JL^2\norm g_1/\lambda)$, since each costs
at most a constant times $L^2$ times the rectangle area, including
the case of a side of length one. Each remaining input difference
has sum zero on its rectangle. Subtract the kernel at the corner
and use the shift estimate just proved with $a\le2^j$. The sum
of the input masses is at most $2\norm g_1$, so Markov's inequality
finishes the proof on the lattice. Summable inputs follow by
truncation.

For transfer, restrict $g(\tau+x+cy)$ to a large square and average
the lattice bound over uniform $\tau$. The expected input mass is
the area times $\norm g_1$ on the cycle. At an interior site the
unrestricted output has the cycle distribution and the restriction
changes it by at most $\norm g_\infty$ times the kernel tails
beyond the boundary margin. First let the square grow at fixed
margin, then let the margin grow and the threshold approach
$\lambda$ from below. There are finitely many summable kernels,
and the argument for the maximal average needs only a margin
containing all its boxes.
\end{proof}

\stephead{Many directions at once.}
Fix the projection onto the cycle and an aspect ratio $\kappa>0$.
Consider boxes $|y|\le h$, $|x+Ay|\le\kappa h$ with $|A|\le M_0$,
$A$ integral, $h\ge1$, $\kappa h\ge s_0\ge1$.
The maximum of the averages of $|f|$ over these boxes has $L^2$ norm at most
\begin{equation}\label{eq:dir}
 C(1+M_0/s_0)\log(2+M_0/\kappa)\norm f_2 .
\end{equation}
Indeed, let $K$ be the supremum of the operator norms for aspect
ratios $\kappa'\ge\kappa$, finite on the fixed cycle. At one $\kappa'$ select
one box per centre and call the averaging operator $T$. The kernel
of $TT^*$ uses the convolution of two box probabilities, computed
on the lattice before projection. For heights $h\le H$ each row
of the overlap has size $O(\kappa'h)$. There are at most
$2\lfloor h\rfloor+1$ rows. Let $\eta$ be the absolute slope difference.
For $\eta=0$ this row bound suffices. For $\eta>0$ the horizontal
intervals can meet on only $O(1+\kappa'H/\eta)$ rows.
Thus at any shift the convolution is bounded by
\[
 \frac{C(1+M_0/s_0)}{H(\kappa'H+\eta h)}
\]
inside a box at the taller slope of radii $2\kappa'H+\eta h,2H$ and
vanishes outside. Round the width up to $2^j(2\kappa'H)$, $j\ge0$.
There are $O(\log(2+M_0/\kappa))$ choices. For each, the enlarged average
depends only on the taller box. Positivity therefore bounds $TT^*$
by the sum of those operators and their adjoints times
$C(1+M_0/s_0)$. Take norms, approximate the maxima by selections
and divide the resulting bound on $K^2$ by $K$.

\subsection{Fluctuations near a line}\label{sec:gl-signals}

Use characters $e(\xi\tau)$ of the cycle, so $\xi$ is an integer
multiple of the reciprocal period modulo one. Set
$\omega=B\xi\bmod 1$ and $\Delta(z)=1-e(-z)$. We denote an operator
and its Fourier symbol by the same letter. Sliding either window
by one day gives $\Delta(\xi)\widehat{W_h S}=\Delta(h\xi)\widehat S$,
hence
\begin{equation}\label{eq:gl-identity}
 \Delta(\xi)\widehat F=\Delta(\omega)\widehat S,\qquad
 \Delta(\omega-A\xi)\widehat F=\Delta(\omega)\widehat E .
\end{equation}
Away from the line $\omega=A\xi$ modulo one we can recover $F$
from $E$, which has small mean for most groups.

\stephead{Counting visits in packets.}
We shall need the tails of a smoothing kernel to offset powers of $H$.
We take smooth bumps with derivatives of order $p$ bounded by
$C^{p+1}(p!)^2$. A probability bump of arbitrarily small support
is obtained by convolving uniform densities of widths $c/j^2$,
$j\ge1$. Differentiate the first $p$ factors once and bound the
next in supremum norm. Convolving an indicator with such a bump
gives smooth plateaux. Products and analytic factors on compact
sets preserve the bounds by Leibniz's rule. Integrating by parts
$\lfloor c'\sqrt u\rfloor$ times at scaled distance $u$ gives decay
$C\exp(-c'\sqrt u)$ in \eqref{eq:gl-kernel}, with the same volume
factor and $c'$ decreased as needed.

Normalize the squared inverse transform of a nonnegative even bump
in $(-1/1000,1/1000)$ to a probability density $\phi$ on $\R$.
Then $\phi$ has a positive minimum on $[-12,12]$ by the cosine bound.
Write $\psi=\widehat\phi$. The multiplier $\psi(d\xi)$ has probability
weights $\phi(j/d)/d$. For any packet $I$ put
\[
 X_I(z)=\sum_{|v|\le10d}S_I(z-B+v).
 \qquad \psi(d\xi)F_I\ge cX_I .
\]
Each counted visit contributes at $A\ge d$ sites within $12d$ to
the convolution with $V$, proving the inequality. In particular
$X_{\rm all}=O(n^9)$. Individually, for every actual cell $\ell$ with
$\overline E_\ell\le\delta/16$ we have
\begin{equation}\label{eq:fluct}
 \Prob\{|\psi(d\xi)(F_\ell-\overline F_\ell)|\ge\delta/2\}>1/3 .
\end{equation}
Choose $c_1$ so the weight beyond $c_1d$ is at most $1/16$, and
$\delta$ so small that enlarging all visit intervals by $c_1d$
at either end covers at most $(1+2c_1)\overline V_\ell<1/4$
of the cycle. Outside, the smoothed $F_\ell$ has integral at most
$\overline V_\ell/16+\overline E_\ell\le33\delta/256$, and must
reach $7\delta/16$ to be within $\delta/2$ of its mean. Apply Markov.

\stephead{Watching a single interval of slopes.}
Use $\chi_v$ at slope $\omega/(d\xi)$, zero on the vertical axis
for nonempty $v$. At a terminal cell $I$ of a test,
$\psi(d\xi)(F_I-\overline F_I)$ differs from $G_I=\psi(d\xi)\chi_I F_I$
by a function whose weak first norm is at most
\begin{equation}\label{eq:weakcone}
 C P_s L_s^7\log(2\mu)\overline E_I .
\end{equation}
Here the weak first norm is $\sup_{u>0}u\Prob\{|f|>u\}$.
For a sum of $q$ functions it is bounded by $C\log(2q)$ times the sum
of their weak norms. Remove values above $u$ by a union bound, ignore
those below $u/(2q)$ and integrate tails in between before applying Markov.

For one cell of slope $A/d$ inside $I$ the omitted multiplier on $E$ is
\[
 \psi(d\xi)(1-\chi_I)\Delta(\omega)/\Delta(\omega-A\xi)
\]
with value zero at the origin and at the removed pole.
For $|\omega|\ge1/16$ use a smooth partition and bounded kernel
mass, since $|A\xi|\le1/250$ on the support. Inside $|\omega|\le1/8$
first apply the smooth factors including the ratio of the two values
of $\Delta(t)/t$ (continued at zero). They have bounded kernel mass
in $(d\xi,\omega)$ by \eqref{eq:gl-kernel}. In the sheared coordinates
$z=((d/P_s)\xi,\omega-A\xi)$ without wrap, the remaining factor is
$(1-\chi_I)(1+(A/d)P_s z_1/z_2)$.
The argument of the centred cutoff is $z_2/z_1+P_s(A/d-a_I)$.
By the plateau margin the product vanishes for
$|z_2/z_1|<\eps_s/2$ and has derivatives through six on the unit
circle bounded by $C P_s L_s^7$. It is smooth at the vertical
axis. Split $0<|z|<1/5$ into dyadic annuli by differencing a smooth
cutoff equal to one there and supported in $|z|<1/3$. Apply
Lemma~\ref{lem:gl-weak} with $d'=d/P_s$ and projection $B-A$,
then sum within $I$. Only finitely many annuli meet the nonzero
cycle spectrum.

\stephead{Recovering the count with two adjacent windows.}
Let $Y=2^r$, $r\ge1$, $N=dY$ and $w=(N\xi,Y\omega)$.
Choose a smooth radial cutoff $\lambda$ equal to one up to $1/32$
and zero beyond $1/16$. Multiply $\lambda(w/2)-\lambda(w)$ by
a smooth cutoff selecting slopes $[1/2,3]$ on this annulus,
supported where $1/300<|w_1|,|w_2|<1/6$, to obtain $\theta$.
Use the derivative bounds above. For each $r$ define
\[
 Q=Q_r(w)=\theta(w)\psi(w_1/Y)
             \frac{N\Delta(w_1/N)}{\Delta(w_1)^2},
 \qquad (T_N f)(z)=\frac{W_N f(z)-W_N f(z-N)}N .
\]
Extend $Q$ by zero off the support of $\theta$.
The profiles $Q_r$ have the uniform derivative bounds above, since
$|w_1|$ stays away from zero and $N\Delta(w_1/N)$ has uniformly
bounded derivatives of every positive order. The operator $T_N$ takes the difference of the means on two adjacent windows.
Its symbol is $\Delta(N\xi)^2/(N\Delta(\xi))$, bounded by
$C\min(N|\xi|,1/(N|\xi|))$ for $\xi\ne0$, zero otherwise.
For $Z_{v,r}=Q\chi_v F_v$, including the root with $\chi_\varnothing=1$,
we have
\begin{equation}\label{eq:recover}
 G_I=\sum_r T_N Z_{I,r},\qquad
 \Big\|\sum_r T_N u_r\Big\|_2^2\le C\sum_r\norm{u_r}_2^2 .
\end{equation}
Indeed $T_NQ$ has symbol $\theta(w)\psi(d\xi)$.
The differences of $\lambda$ telescope on the cone since there
$|(d\xi,\omega)|<1/32$ on the smoothing support. The second assertion
follows by summing the squared bounds and using Plancherel. Fix any
common finite cutoff including all relevant radii on the cycle.

\subsection{Separating successive digits}\label{sec:gl-errors}
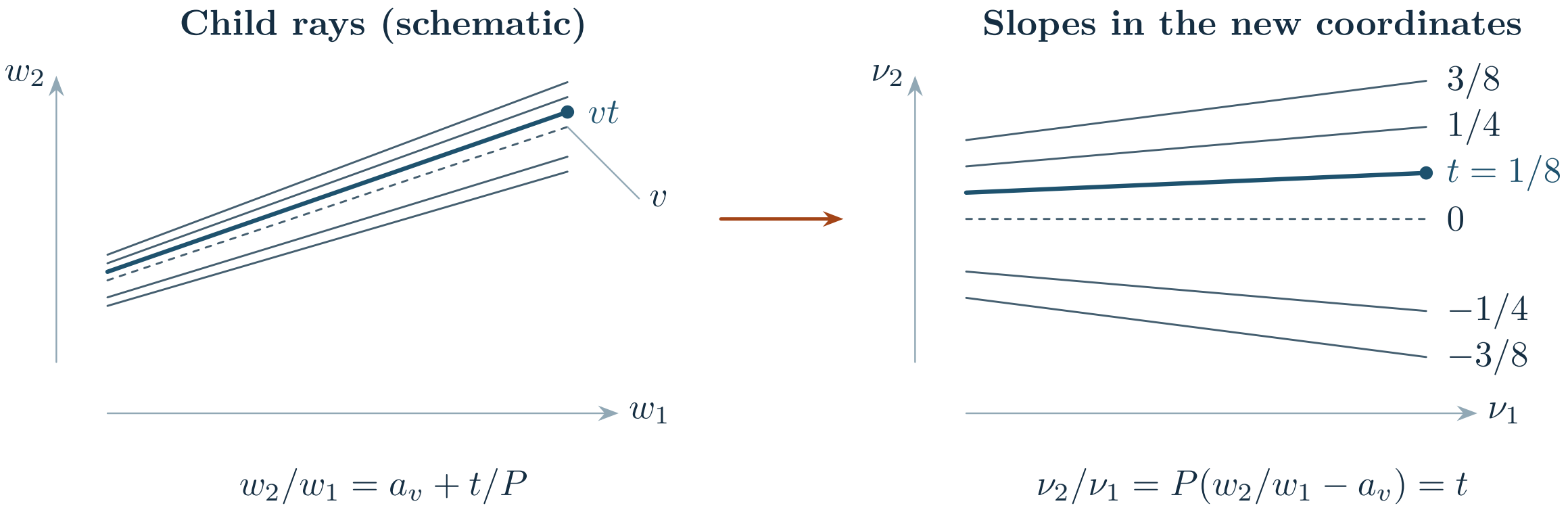
\begin{figure}[!htb]
\centering
% Compare a ray with the dashed parent in each panel. Five later grid
% values before omissions. Both fans extrapolate to x=-55 locally.
% The parent in w has slope 3/2. Enlarge 1/P to 1/2 for visibility.
% In nu the vertical unit is 36/105 times the horizontal unit.
\begin{tikzpicture}[illustration]
  \node[paneltitle,anchor=base] at (32,0) {Child rays (schematic)};
  \node[paneltitle,anchor=base] at (117,0) {Slopes in the new coordinates};
  \foreach \offset/\ordinate/\abscissa in {0/w_2/w_1,84/\nu_2/\nu_1}{
    \begin{scope}[shift={(\offset,0)}]
      \draw[guide,->] (0,32) -- (0,4) node[left=1mm] {$\ordinate$};
      \draw[guide,->] (5,37) -- (55,37) node[right=1mm] {$\abscissa$};
      \ifnum\offset=0
        \def\start{24}\def\finish{9}\def\gap{1.458333}
      \else
        \def\start{18}\def\finish{18}\def\gap{4.5}
      \fi
      \draw[cut] (5,\start) -- (50,\finish);
      \foreach \i in {-3,-2,2,3}
        \draw[figMuted] (5,\start-4*\i*\gap/7) -- (50,\finish-\i*\gap);
      \draw[figBlue,line width=1.2pt] (5,\start-4*\gap/7) -- (50,\finish-\gap);
      \fill[figBlue] (50,\finish-\gap) circle[radius=.65mm];
    \end{scope}
  }
  \node[anchor=west,text=figBlue] at (52,7.54) {$vt$};
  \draw[guide] (50,9) -- (57,16);
  \node[anchor=west] at (58,16) {$v$};
  \foreach \i/\num/\den in {-3/-3/8,-2/-1/4,2/1/4,3/3/8}
    \node[anchor=west] at (136,18-4.5*\i) {$\num/\den$};
  \node[anchor=west,text=figBlue] at (136,13.5) {$t=1/8$};
  \node[anchor=west] at (136,18) {$0$};
  \draw[intervention,->] (65,18) -- (77,18);
  \node[anchor=base] at (32,45) {$w_2/w_1=a_v+t/P$};
  \node[anchor=base] at (117,45) {$\nu_2/\nu_1=P(w_2/w_1-a_v)=t$};
\end{tikzpicture}
\caption{A schematic grid at a later digit ($j>1$), shifted to show simple fractions. Both
origins lie outside the panels. The left panel exaggerates the separation
from the dashed parent ray. On the right the slopes are the digits.}
\label{fig:slopes}
\end{figure}

We measure the root by a local mean square. For each of our tests
suppose that off the same set $\Gamma$ we have
\begin{equation}\label{eq:root}
 \int_{\Gamma^c}\sum_r M_4|Z_{\varnothing,r}|^2\le k e^{-K_0\Lambda},
 \qquad |\Gamma|\le n^{-1/2}.
\end{equation}
Here $M_4$ is the first average defined just below, $K_0$ is a
large constant, and $|\cdot|$ on the cycle denotes probability.
We prove the two conclusions announced in Section~\ref{sec:gl-list}
under this hypothesis, then verify it by backward induction.
Fix the stage $j$ and a parent $v$ of length $j-1$. Write
\[
 P=P_{j-1},\quad H=H_j,\quad l=L_j,\quad \eps=\eps_j,\quad
 D=D_j,\quad Y'=PY .
\]
Use coordinates $(X,y)=(x+a_vdy,y)$ with projection $X+(B-a_vd)y$.
Here $N/Y'=d/P$ is a power of two. Use scaled frequencies
$\nu=(N\xi,Y'\omega')$ with $\omega'=\omega-a_vd\xi\bmod 1$.
On the support of $Q$ there is no wrap, since
$|\omega-a_vd\xi|\le3/(6Y)\le1/4$. Thus $\nu_1=w_1$ and
$\nu_2=P(w_2-a_vw_1)$. A ray of slope $a_{vt}=a_v+t/P$ in $w$
has slope $t$ in $\nu$, as in Figure~\ref{fig:slopes}.

Write $M_a$ for the uniform average over
\[
 \bB_v(a)=\{(X,y)\in\Z^2: |X|\le aDHN,\ |y|\le aDHY'\}.
\]
It depends on $i,v,r$. We suppress $r$ when describing one annulus.

Put $\mathcal S_v=\sum_t Z_{vt}$ and $U_v=Z_v-\mathcal S_v$.
Since the root includes the actual input, \eqref{eq:gl-identity} gives
\begin{equation}\label{eq:gl-parent}
 U_v=\sum_t\sum_{\ell\succeq vt} Q(\chi_v-\chi_{vt})
        \frac{\Delta(\omega)}{\Delta(\omega-a_\ell d\xi)}E_\ell ,
\end{equation}
where $\ell\succeq vt$ ranges over surviving cells with that prefix. For
$c_\ell=P(a_\ell-a_v)$ the difference multiplier is supported where
\[
 |\nu_1|\ge1/300,\qquad |\nu_2|\le1/6,\qquad
 |\nu_2-c_\ell\nu_1|\ge \eps|\nu_1|/(2H) .
\]
The middle bound uses $Q$ at the root and the parent cone elsewhere.
For the last bound, a smaller distance puts both cutoffs on their
plateaux by the leaf margin. Thus we extend by zero at the pole.
The quotient in \eqref{eq:gl-parent} equals
\[
 P\frac{Y\Delta((a_v\nu_1+\nu_2/P)/Y)}
           {Y'\Delta((\nu_2-c_\ell\nu_1)/Y')}.
\]
The denominator is $\nu_2-c_\ell\nu_1$ times a uniformly smooth
factor bounded away from zero since $|\nu_2-c_\ell\nu_1|/Y'\le1/4$.
Its reciprocal costs $O(Hl)$ and each derivative costs at most
one more such factor. The numerator $Y\Delta(\omega)$ has bounded derivatives.
The child cutoff has argument $H(\nu_2/\nu_1-t)$, so derivatives
of order $h$ cost $O((Hl)^h)$, which covers the parent cutoff too
since $L_{j-1}\lesssim l$ for $j>1$. The smooth symbols in these
coordinates agree with the sheared ones throughout the square by
the no-wrap bound on $Q$. Thus in Lemma~\ref{lem:gl-weak} we can take
$J\lesssim P(Hl)^7$.

For a parent indexed by $v$ put
$R_v=(\sum_r M_4|U_v|^2)^{1/2}$. The box factor $4DH$ enters
squared in the weak estimate. The $\log(2k/P)$ loss for adding the
terms in one parent is $O(l)$ since $k/P\le H^{22}$ in the
individual test by construction, while in a packet test
$\log k\le8L\le l$. Thus
\begin{equation}\label{eq:raw}
 \frac1P\sum_v\Prob\{R_v>u\}\le C l^{28}H^9 e_i/u .
\end{equation}

\stephead{A second local test.}
To localize without mixing the strips, we need very little control far
from a centre. For dyadic $a\ge1$ put
\[
 R'_v=\sum_a a^{-4}\left(\sum_r M_{8a}|\mathcal S_v|^2\right)^{1/2}.
\]
The weak first norm averaged over parents is at most
$C H^{12}l^{30} k/P$. Indeed apply the same lemma to each
$Q\chi_{vt}$ in the parent coordinates. Its derivatives cost
$O((Hl)^6)$ and its input is $F_{vt}$. Sum these means using
$\sum\overline F_\ell\le k$ at this scale by \eqref{eq:gl-cost} and $e_i\le L^3$. The box cost is
$O(a^2D^2H^2)$. Even giving each of the $H$ children just a
$1/H$ share of the threshold costs only $O(a^2H^9l^{26} k/P)$
in weak first norm before the weight $a^{-4}$.
Give the summand at $a$ a fraction proportional
to $1/a$ of the threshold and sum the resulting geometric series.
In particular, excluding $R'_v>\exp(l^2)$ costs on average
at most $H^{-100}$ in the individual test and $n^{-100}$ in a
packet test for sufficiently large $X_0$ and $n$.

\stephead{Which centres to keep.}
At stage $j$ write $\mathcal C_j$ for failures common to all parents
and $\mathcal D_v$ for failures specific to parent $v$. A centre
passes at $v$ if it belongs to $\Omega_v=(\mathcal C_j\cup\mathcal D_v)^c$.
Put a centre in $\mathcal D_v$ if $R_v>u_j$ or $R'_v>\exp(l^2)$.
In a packet test start with $\mathcal C_1=\Gamma$ so we can charge
$\Gamma$ just once for all packets. In the individual test take
$\mathcal C_1=\varnothing$ and add $\Gamma$ to $\mathcal D_\varnothing$.

At later stages write $v=v^-t_-$ and use the subscript $-$
for the preceding parameters. For every $r$ consider the box in
the current coordinates with radii
\begin{equation}\label{eq:gl-inherit}
 40D_-H_-N,\qquad 40D_- H Y' .
\end{equation}
If more than $1/(2D_-^2)$ of the box lies in $\mathcal C_{j-1}$,
put the centre in $\mathcal C_j$, taking the union over all $v$.
If more than $1/(2D_-^2)$ lies in $\mathcal D_{v^-}$, add the
centre to $\mathcal D_v$ alone. At a passing centre at most
$D_-^{-2}$ of the box therefore fails at $v^-$.

In a packet test $|\mathcal C_j|\le\mathcal P|\Gamma|$.
Indeed \eqref{eq:dir} applies with $M_0=2d$, $s_0=d$ and
$\kappa=H_-d/(HP)\ge d/k$. Chebyshev costs $L^{O(1)}$ per stage
and there are $O(\log L)$ stages. For each fixed $v$ the boxes
are nested in $r$. By Lemma~\ref{lem:gl-weak} the mean
$b_j=P^{-1}\sum_v|\mathcal D_v|$ satisfies
\[
 b_j\lesssim D_-^2 b_{j-1}+l^{28}H^9 e_i/u_j+\eta_j ,
 \quad
 \eta_j=\begin{cases}H^{-100}&\text{individual},\\
                      n^{-100}&\text{packet}.\end{cases}
\]
At the root replace the first term by $|\Gamma|$ in the individual
test and by zero in a packet test.
The averaging works because all formal parents have equal numbers
of children.

Retain a child value at each $r$ if $M_1\ind_{\Omega_v}\ge1/2$,
setting it to zero otherwise. Write $\widetilde Z_{vt}$ for
this array. By symmetry of the boxes,
\begin{equation}\label{eq:retain}
 \norm{\widetilde Z_{vt}}_2^2\le
 2\int_{\Omega_v} M_1|Z_{vt}|^2 .
\end{equation}

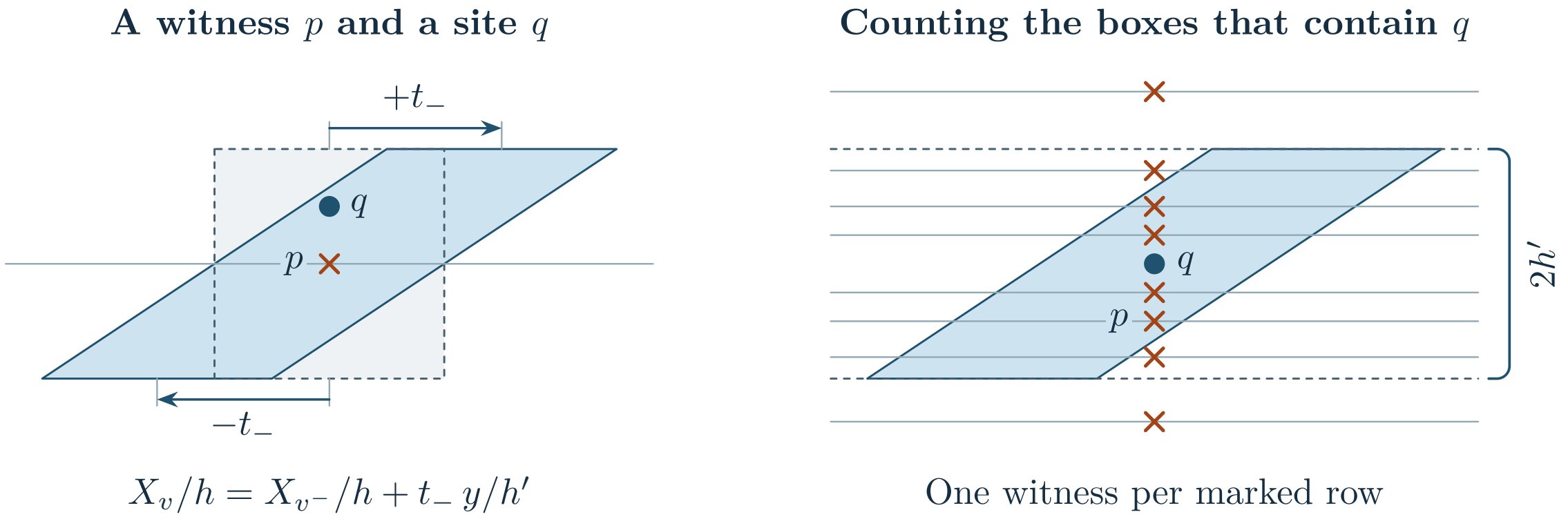
\begin{figure}[!htb]
\centering
% Unit lengths are h and h'. Positive y points up.
% One cross per sample row. The same p-to-q displacement in both panels.
\begin{tikzpicture}[illustration]
  \node[paneltitle,anchor=base] at (0,0) {\mbox{A witness $p$ and a site $q$}};
  \node[paneltitle,anchor=base] at (79,0) {Counting the boxes that contain $q$};
  \def\parentbox{(-27.5,11) -- (-5.5,11) -- (27.5,-11) -- (5.5,-11) -- cycle}
  \def\chosen#1#2{\draw[intervention]
    (#1-.85,#2-.85) -- (#1+.85,#2+.85) (#1-.85,#2+.85) -- (#1+.85,#2-.85);}
  \foreach \offset in {0,79}{
    \begin{scope}[shift={(\offset,22)}]
      \ifnum\offset=0
        \path[context] (-11,-11) rectangle (11,11);
      \fi
      \path[secondary,draw=figBlue] \parentbox;
      \ifnum\offset=0
        \draw[cut] (-11,-11) rectangle (11,11);
        \draw[guide] (-31,0) -- (31,0);
        \foreach \s in {-1,1}{
          \draw[guide] (0,-11*\s) -- (0,-13.6*\s)
            (16.5*\s,-11*\s) -- (16.5*\s,-13.6*\s);
          \draw[link] (0,-13*\s) -- (16.5*\s,-13*\s);
        }
        \node at (8.25,-15.7) {$+t_-$};
        \node at (-8.25,15.7) {$-t_-$};
        \chosen{0}{0}
        \node[fill=figLight,inner sep=.35mm] at (-3.4,0) {$p$};
        \fill[figBlue] (0,-5.5) circle[radius=1mm];
        \node[anchor=west] at (2,-5.5) {$q$};
      \else
        \foreach \a/\b in {0/-16.5,0/-8.9375,0/-5.5,0/-2.75,0/2.75,0/5.5,0/8.9375,0/15.125}{
          \draw[guide] (-31,\b) -- (31,\b);
          \chosen{\a}{\b}
        }
        \node[fill=figLight,inner sep=.35mm] at (-3.4,5.5) {$p$};
        \fill[figBlue] (0,0) circle[radius=1mm];
        \node at (3,0) {$q$};
        \draw[cut] (-31,-11) -- (31,-11) (-31,11) -- (31,11);
        \draw[bracket,draw=figBlue] (32,-11) -- (34,-11) -- (34,11) -- (32,11);
        \node[rotate=90] at (37,0) {$2h'$};
      \fi
    \end{scope}
  }
  \node[anchor=base] at (0,45) {$X_v/h=X_{v^-}/h+t_-\,y/h'$};
  \node[anchor=base] at (79,45) {One witness per marked row};
\end{tikzpicture}
\caption{With $t_-=3/2$ for illustration, the shear takes the
dashed square about $p$ to the shaded box. By symmetry, the box
about $p$ contains $q$ exactly when the box about $q$ contains $p$.
Six of the eight witnesses lie in the strip and four in the box.}
\label{fig:rows}
\end{figure}

\stephead{How many rows can be affected.}
At a centre in $\Omega_v$ mark every row of $\bB_v(4)$ containing
a site discarded from $\widetilde Z_v$ at the preceding stage. At the
root mark none. Otherwise choose one witness on each marked row.
The preceding unit box has radii $h=D_-H_-N$ and $h'=D_-Y'$.
In the current coordinates its displacements satisfy
\[
 X_v=X_{v^-}+t_-d y/P_{j-2},\qquad |X_v|\le3h,\quad |y|\le h' .
\]
This change of coordinates is a lattice bijection. Since
$D\le D_-$ and $H\le H_-$ the witnesses lie within radii
$4h,4Hh'$. Thus their translated preceding boxes fit in
\eqref{eq:gl-inherit}. More than half of each such box projects to
$\Omega_{v^-}^c$. A lattice site can be counted at most $2h'+1$
times because the witnesses have distinct row coordinates.
Figure~\ref{fig:rows} illustrates this count. The rectangle in \eqref{eq:gl-inherit} has at most $1600H$ times the
cardinality of the preceding unit box. The number of marked rows
is therefore at most
\[
 3200H(2h'+1)D_-^{-2}\le 9600 H Y'/D_-\le H Y'/\sqrt D
\]
for sufficiently large $X_0$. Multiplicities on the cycle have no
effect on this count.

\stephead{A window that preserves separation.}
Fix $\tau\in\Omega_v$ and $r$. Lift every child function $Z_{vt}$
to $Z_{vt}(\tau+X+(B-a_vd)y)$ on $\Z^2$.
Let $\bE$ denote the marked rows. We want to estimate both
$\mathcal S_v$ and the individual children from the values of
$\mathcal S_v$ off $\bE$.

Convolve the indicator of $\bB_v(2)$ on the lattice with the
product of the two sampled probability kernels from
Section~\ref{sec:gl-signals}, at scales
$10^5 HN/\eps$ and $10^5 HY'/\eps$. The resulting window $\Phi$
satisfies $0\le\Phi\le1$ and
\[
 \Phi\ge1/2 \ \text{on }\bB_v(1),\qquad
 \Phi^2\lesssim\exp(-c\sqrt{aD\eps})
   \ \text{on }\bB_v(8a)\setminus\bB_v(4a).
\]
Indeed the margin for the first bound is $D\eps/10^5$ in units of
the kernel scales. On the outer shell at least one coordinate has
a gap of at least $2aD\eps/10^5$ from the double box in its units.
Sum the exponential tails, using $D\eps\ge l^9$.
Each lift is a finite sum of characters. On a child the frequencies
satisfy $|\nu_2-t\nu_1|\le(1-\eps)|\nu_1|/(2H)$. Multiplication by
$\Phi$ moves each $\nu$ coordinate by at most $\eta=10^{-5}\eps/H$.
The new first coordinate $\alpha$ satisfies $1/600\le|\alpha|\le1/5$.
The new second coordinate differs from $t\alpha$ by at most
\[
 (1-\eps)|\alpha|/(2H)+4\eta\le(1-\eps/2)|\alpha|/(2H),
\]
since $|t|\le2$. There is no wrap, as the original scaled coordinates
are bounded by $1/6$ in modulus and $N,Y'\ge2$. The new strips
\eqref{eq:gl-strips} are disjoint by spacing $1/H$.

The windowed lifts are square summable, so by orthogonality on
the full lattice,
\[
 \norm{\Phi\mathcal S_v}_2^2=\sum_t\norm{\Phi Z_{vt}}_2^2 .
\]
Apply Lemma~\ref{lem:gl-digit} to the partial Fourier transform of
$\Phi\mathcal S_v$ in $X$ for almost every first frequency, then
integrate. At least $\eps/2$ of the squared norm remains off
$\bE$, even if the marked rows are removed along their entire
lengths.

\stephead{Integrated energy.}
Sum \eqref{eq:retain} over the children and radii at this parent.
The right side is bounded by $C l$ times the integral over
$\Omega_v$ of the windowed energy of the sum off the marked rows,
summed over $r$ and divided at each $r$ by the unit box volume.
Inside the fourfold box the sum there equals $\widetilde Z_v-U_v$,
with the actual root used at the first stage. The exterior contributes
before the factor $C l$ at most
\[
 C\sum_{a}a^{10}\exp(-c\sqrt{aD\eps})\,\exp(2l^2)\le H^{-100}
\]
by the second local test and the shell volume ratio $O(a^2)$.
Thus if $A_j$ is the sum of all retained squared norms at stage $j$
over nodes and radii divided by $k$, then
\begin{equation}\label{eq:energy}
 A_j\lesssim l\left(A_{j-1}+\frac Pk
 \left[H^{-100}+\min\{u_j^2,C l^{28}H^9 e_i u_j\}\right]\right).
\end{equation}
Use $A_0=e^{-K_0\Lambda}$ by \eqref{eq:root}. Later, integrate
the retained parent over the full cycle. The minimum follows from
the first test and integration of \eqref{eq:raw} up to $u_j$.

For a terminal $I$ with last parent $v$ exclude output centres where
$M_2\ind_{\mathcal C_s}>1/32$ or $M_2\ind_{\mathcal D_v}>1/32$
at any radius.
The common union again costs at most $\mathcal P|\Gamma|$ and the
mean individual loss is $O(b_s)$. At a passing centre each unit
box translated by one of the $2N$ shifts of $T_N$ lies in the
double box of at most four times its volume. The failure fraction
in the translated box is at most $4(2/32)=1/4$, so the value is retained.
Thus \eqref{eq:recover} gives
\begin{equation}\label{eq:out}
 \sum_I\int_{\text{passing outputs for }I}|G_I|^2\le C k A_s .
\end{equation}

\subsection{Two consequences of the same estimate}

\stephead{Individual directions.}
Assume $e_i\le\sigma$. Use $u_j=H^{-1/4}\sqrt{k/P}$. Then
$H^{20}\lesssim_{X_0}k/P\le H^{22}$ by the digit lengths, including
the last twenty where $H$ is bounded in terms of $X_0$. Thus the
local contributions to $b_j$ and $A_j$ are at most
\[
 C(X_0)\sigma l^{28}H^{-3/4}+C H^{-100},
 \qquad C l H^{-1/2},
\]
respectively. The product $\prod_{h=j}^s C L_h^{40}$ bounds their
subsequent amplification. It is at most $H_j^{1/4}$ for large $X_0$:
its logarithm grows at most quadratically in $s-j$ plus
$O((1+s-j)\log X_0)$, whereas $\log H_j$ grows at least
geometrically backwards from order $X_0$ outside the last twenty.
The whole product is also $\mathcal P$. Choose $K_0$ larger than
its exponential constant. The root terms are then $o(1)$ and
\[
 A_s\lesssim\sum_j H_j^{-1/4}+o(1),\qquad
 b_s\le C(X_0)\sigma+C\sum_jH_j^{-99}+o(1).
\]
Choose $X_0$ large and then $\sigma$ small. By \eqref{eq:fluct}
at least a quarter of the cell and day pairs fluctuate by $\delta/2$,
since the omissions cost a tenth of the cells and
$\overline E_\ell>\delta/16$ costs at most $16\sigma/\delta$ cells.
By \eqref{eq:weakcone}, averaging the discarded probabilities at
threshold $\delta/4$ costs $O_{X_0}(\sigma)$. Hence the left side
of \eqref{eq:out} divided by $k$ is at least $(\delta/4)^2/6$,
a contradiction for these choices.

\stephead{Packets.}
For each tested size $\mu$ and dyadic $1\le z\le n^{20}$ use
$u_j=z\mu H^9$. Then
\[
 b_s\le\mathcal P/(z\mu),\qquad A_s\le\mathcal P z .
\]
Indeed $H^9$ cancels in the first estimate. In the second use the
linear term of \eqref{eq:energy}. After dividing by $k$, the
resolution contributes $P H^{18}\mu/k$. This is affordable since
$P H^{18}\le L^{O(1)}k/\mu$ by the rule for reading digits.
Indeed before the last twenty digits $H^{20}$ fits within the
remaining number of terminal packets per parent. At the last twenty
$H$ is polynomial in $L$.
Only polynomial factors in $L$ accumulate per step and there are
$O(\log L)$ steps.

Let $\mathcal C$ be the union of the common output failures for all
packet tests, independent of $z$. Its measure is $\le\mathcal P|\Gamma|$.
For an absolute $C_1$ we have
\[
 \sum_{|I|=\mu}\Prob\{\mathcal C^c,\ X_I>C_1 z\mu\}
        \le\mathcal P k/(z\mu^2).
\]
Indeed $\psi(d\xi)F_I\ge cX_I$ and $\overline F_I\le\mu+\overline E_I$.
Charge the excess of the mean by $\sum\overline E_I/(z\mu)$,
the discarded parts by \eqref{eq:weakcone} with $P_s=k/\mu$,
the individual failures by $O(b_s k/\mu)$, and the remaining
events by \eqref{eq:out} at threshold $z\mu$. Summing these tails
up to the polynomial cap gives
\begin{equation}\label{eq:pack}
 \sum_{|I|=\mu}\int_{\mathcal C^c}(X_I-C_1\mu)_+
           \le\mathcal P k/\mu .
\end{equation}
This holds at size one by the means. At any missing dyadic size,
subdivide into packets of the next smaller available size. Since the ratio is at most $L^{O(1)}$, the estimate extends to
every dyadic size up to and including $k$, the whole grid.

\subsection{When different slopes coincide modulo one}\label{sec:wrap}

Consider the effect of this scale $d$ on an earlier one $d/q$ in
the same block. Here $q$ is a power of 4096. Use the earlier
$Q$, so $N=dY/q$. For $2\le Y\le q$ the lines
$\omega=A_\ell\xi\bmod 1$ can return many times to the support of $Q$.
We shall replace $Q V_{\rm all}$ by a function $Z$ with
\begin{equation}\label{eq:transfer}
 \norm Z_2^2\le q^{O(1)}\mathcal P k .
\end{equation}
Below we specify exactly where the replacement agrees up to $n^{-100}$.

Remove $\mathcal C$ and the sites where the visit count at radius
$6d$ in place of $10d$ exceeds $2C_1 k$. Call the remaining set $G$.
Let $w(z)$ be the fraction of the $2d+1$ days centred on $z$
that belong to $G$, so
\[
 w(z)=\frac{1}{2d+1}\sum_{u=-d}^{d}\ind_G(z+u).
\]
Since each $V_\ell(z)$ counts visits between $z-B+1$ and
$z-B+A_\ell$, we have
\[
  w V_{\rm all}\le2C_1 k,\qquad
  \sum_{|I|=\mu}\int(wV_I-C_1\mu)_+\le \mathcal P k/\mu .
\]
Indeed each neighbour in $G$ sees all those visits, so we can
average \eqref{eq:pack} over the same translations.

\stephead{Differences of weighted averages.}
For each $\ell$ translate by $D=B-A_\ell$ and write
$\partial_D f(z)=f(z)-f(z-D)$. Sliding the visits by a whole
deadline costs at most twice the mean surplus. In fact $V_\ell(z)$ counts
visits from $z-B+1$ to $z-D$, so
\[
 \partial_D V_\ell(z)= E_\ell(z-D)-E_\ell(z-B),\qquad
 \norm{\partial_D V_\ell}_1\le 2\overline E_\ell .
\]
At dyadic radii $1\le R\le k$ average $w,wV_\ell$ along this orbit
with weights $(1-|b|/R)_+/R$ at $z-bD$, obtaining $a_R,b_R$,
respectively. Where $a_R$ is large, $b_R/a_R$ is a local mean
using just the available weights. To compare two radii while keeping
exact cancellation on constants even at small weights, write $a_R^*=\max(a_R,1/2)$ and set
\[
 v_{\ell,R}=\frac{a_{2R}b_R-a_R b_{2R}}{a_R^*a_{2R}^*}\quad(R<k),
 \qquad v_{\ell,k}=b_k/a_k^* .
\]
Where every $a_R\ge1/2$ these telescope to $V_\ell$ since the
radius-one average is the identity. Even elsewhere, putting
$M=|v_{\ell,R}|+R|\partial_D v_{\ell,R}|$, we have
\begin{equation}\label{eq:orbit}
 M(z)\lesssim R^{-1}\sum_{|b|\le3R}(wV_\ell)(z-bD),
 \qquad \int M\lesssim R\overline E_\ell\quad(R<k).
\end{equation}
The pointwise bound includes $R=k$. The averaging coefficients
are $O(1/R)$ with differences $O(1/R^2)$, and the reciprocal
denominators are bounded with differences $O(1/R)$. For the
integral, at both $z$ and $z-D$ subtract the same $V_\ell(z)$
from all input values of $V_\ell$. For $R<k$ this leaves both
numerators unchanged. Thus the right side for $M(z)$ can be replaced by
\[
 \frac{C}{R}\sum_{|b|\le3R}w(z-bD)|V_\ell(z-bD)-V_\ell(z)|.
\]
Bound the weights by one, integrate and telescope at most $3R$
differences in each summand. This argument counts orbit indices even on short cycles.

\stephead{One radius.}
Set $Z=\sum_{R,\ell}Qv_{\ell,R}$. At fixed $R$, group the cells in
packets of size $\mu=k/R$. Choose a representative step $D_I$ in
each packet and let
\[
 Z_I=Q\sum_{\ell\in I}v_{\ell,R},\qquad Z_I'=R\partial_{D_I} Z_I .
\]
For either output $f_I=Z_I,Z_I'$ we claim
\begin{align}
 \sum_I\norm{f_I}_1&\le q^{O(1)} R(1+e_i),&
 |f_I|&\le K_I*(wV_I),\qquad \norm{K_I}_1\le q^{O(1)} ,
 \label{eq:positive}
\end{align}
with a nonnegative kernel $K_I$. In fact $|D-D_I|\le d/R$.
Split the representative difference into the actual orbit difference
and a horizontal translation difference of length at most $d/R$.
The latter acts on the kernel of $Q$, so even with the factor $R$
it costs only $q^{O(1)}$ by \eqref{eq:gl-kernel}, since $d/N=q/Y$.
Use \eqref{eq:orbit} and, at $R=k$, $\sum\overline V_\ell\le k$.
For the common kernel replace each shift $bD$ in the pointwise
bound by $bD_I$, absorbing a horizontal displacement at most $3d$
in the decay profile. More explicitly, shifting the profile of
order six by $O(d)$ costs a factor $O((1+d/N)^6)$, also for the
unit differences used above. The extra orbit shift in splitting
$\partial_{D_I}$ increases the range to $4R$ at most. Averaging
these translated profiles gives \eqref{eq:positive}.

The excesses $(wV_I-C_1\mu)_+$ have summed squared norm at most
$\mathcal P k$. Indeed use the identity
$(x-a)_+^2=2\int_a^\infty (x-u)_+\,\dx u$. For
$C_1 m'\le u\le2C_1m'$ with $m'=\mu,2\mu,\ldots,k$, sum first
inside each ancestor of size $m'$. Positivity bounds that sum by
the ancestor's excess over $C_1m'$, and the integral costs
$\mathcal P k$ per level. Above $2C_1k$ nothing remains.
Splitting the positive majorant at $C_1\mu$ therefore gives
\[
 \sum_I \norm{f_I}_2^2
 \le q^{O(1)}\left(\mu\sum_I\norm{f_I}_1+\mathcal P k\right)
 \le q^{O(1)}\mathcal P k ,
\]
using $x\le a+b\Rightarrow x^2\le2ax+b^2$ for nonnegative values.
On the support of $Q$,
\[
 \sum_I (1+R^2|\Delta(D_I\xi)|^2)^{-1}\lesssim q .
\]
Indeed $|d\xi|\asymp q/Y\gtrsim1$. Distance at most $a/R$ to an
integer selects $O(a)$ of the $R$ equal slope intervals per integer
for $1\le a\le R$, and $O(q)$ integers. Sum dyadically in $a$.
Weighted Cauchy--Schwarz and Plancherel now bound
$\norm{\sum_I Z_I}_2^2$ by $Cq$ times the summed squared norms
of $Z_I,Z_I'$. Adding $O(L)$ radii proves \eqref{eq:transfer}.

\stephead{Where the replacement agrees.}
Exclude centres where some $a_R<1/2$ for any direction and any
shift $(x,y)$ with $|x|\le L^{10}N$, $|y|\le L^{10}Y$ in the
original lift. On all other centres the telescope is exact on
this box. The remaining kernel mass is $O(\exp(-cL^5))$.
All the input sums are polynomially bounded by \eqref{eq:gl-cost}
and \eqref{eq:orbit}, giving the asserted $n^{-100}$ error.

The exclusion costs at most $(qL)^{O(1)}|G^c|$. The test must allow every position of the kernel at once.
A failed average has $\gtrsim Rd$ pairs $(b,u)$, $|b|\le R, |u|\le d$, projecting
into $G^c$ at that shift, since each weight is $O(1/(Rd))$.
Their lifted sites $(x+u+bA_\ell,y-b)$ are distinct and lie in a
box at slope $A_\ell$ of radii $10dYL^{10}, R+YL^{10}$.
The fraction of the box they occupy is at least
\[
 c\,\frac{Rd}{dYL^{10}(R+YL^{10})}\ge (qL)^{-O(1)},
\]
since $1\le R$ and $Y\le q$. Apply \eqref{eq:dir} with $M_0=2d$,
$s_0=d$ separately for each $R$, then sum. The ratio of the two
radii gives $\log(2+M_0/\kappa)=O(L)$.

\subsection{Closing the argument across scales}

A small exceptional set at a later scale must remain small after
all shifts required in a first box. We allow for these shifts once,
at the creation of each exception. Let $d_*$ be the largest scale
in the chosen block and $E^{[a]}$ the union of translates of $E$
by $x+By$ for $|x|\le a d_*$ and $|y|\le a$. At position $s_i$ use
radius $r_i=(s_i+1)n^{0.44}\le n^{0.45}$ for large $n$. We prove
\eqref{eq:root} with $\gamma_i=|\Gamma_i^{[r_i]}|\le n^{-1/2}$.

Two observations control the cost. First, translating a failure of a
fraction test translates every witness. Thus the enlarged failure set
is contained in the failure set for the enlarged input. This holds
through successive common tests, including their unions. Second, a
fresh exceptional set defined by a high count at scale $d_j$ can be
enlarged by rounding the horizontal translation to a multiple of
$d_j$, keeping the vertical translation exact. For radius $r_j$
the number of resulting pairs is at most
\[
 C(1+r_j)(1+r_jd_*/d_j)\le n^{0.9+o(1)},
\]
since $d_*/d_j\le4096^t=n^{o(1)}$. Thus for the set $G_j$
of Section~\ref{sec:wrap},
\[
 |(G_j^c)^{[r_j-2]}|\le
 \mathcal P\left(\gamma_j+n^{0.9+o(1)}/k_j\right).
\]
Indeed a high count at radius $6d_j$ forces a high count at radius
$10d_j$ on the rounded translate. If the latter lies in $\mathcal C$,
use its single enlargement of radius $r_j$. Otherwise apply
\eqref{eq:pack} at $\mu=k_j$ and Markov at each grid point.
The bound for exclusions at the end of Section~\ref{sec:wrap}
also holds on enlarged inputs, by the first observation.

\stephead{The root at scale $i$.}
Since $Q$ kills constants, \eqref{eq:gl-cost} writes $Q\sum_\ell F_{i\ell}$
as the negative of the sum of $QF$ over all other groups. For each later
scale $j$ in this block with $Y\le q=d_j/d_i$, separate off
$QV_{j,\rm all}$, leaving $QE_{j,\rm all}$. The remaining terms
have uniformly smooth multipliers in $w$ acting on inputs of total
first norm $O(n)$.
\begin{itemize}
\item For the group of offset zero use $F=E$. For every earlier
scale and for each later scale $j$ in this block with $Y>q=d_j/d_i$,
apply $\Delta(\omega)/\Delta(\omega-A\xi)$ to $E$ on the support of $Q$.
Indeed $|\omega-A\xi|\gtrsim (1+A/d_i)/Y$ with no wrap. For earlier
scales $A/d_i\le 2/4096$, and for later ones $A/d_i\ge4096$
and $Y\ge2q$. These bounds and \eqref{eq:gl-cost} suffice also
for six scaled derivatives of the quotient, since each factor
$A/d_i$ from differentiating the denominator is accompanied by
$1/Y$ and the reciprocal denominator costs $O(Y/(1+A/d_i))$.
\item For later blocks apply $\Delta(\omega)/(d_i\Delta(\xi))$
to $d_i S$. The total mean is $O(n^9/b)$ since $A\ge b d_i$.
\end{itemize}
Call the sum of these remaining outputs $T_r$. Exclude where
$(\sum_r M_4|T_r|^2)^{1/2}>e^{-K_0\Lambda}\sqrt{k_i}$ for any first
box. The enlarged fraction is at most
\[
 n^{0.9+o(1)}\,n^{0.8+o(1)} n/\sqrt{k_i}\le n^{-0.8+o(1)} .
\]
Round as before, doubling box radii to cover the horizontal error.
Apply Lemma~\ref{lem:gl-weak} with box factor $n^{0.4+o(1)}$ and
the weak sum over $O(n^9)$ terms for each of $O(L)$ tests.

Now work backwards, starting with no later scale in the block. For
each separated term exclude centres where any shift in any first
box fails the agreement test of Section~\ref{sec:wrap}. These shifts
have radii at most $n^{0.4+o(1)}$ in block units since $Y\le q=n^{o(1)}$.
Their sum with radius $r_i$ fits within $r_j-2$. Taking the union
with the preceding exclusions gives
\[
 \gamma_i\le n^{-0.8+o(1)}
       +\sum_{j>i}\mathcal P\,4096^{O(j-i)}(\gamma_j+n^{-6}).
\]
An increasing path has total increment at most $t$, and there
are at most $2^t$ paths from any start. The resulting bound is
$n^{-0.8+o(1)}\exp(O(t\Lambda))\le n^{-1/2}$ for large $C_0$.

Off $\Gamma_i$ we can use \eqref{eq:transfer} throughout each
required box. Averages preserve integrals, so Cauchy--Schwarz
on the $O(L^2)$ separated terms bounds the left side of
\eqref{eq:root} divided by $k_i$ by
\[
 2e^{-2K_0\Lambda}+O(n^{-100})+
 \mathcal P\sum_{a\ge1}4096^{O(a)}e^{-a C_0\Lambda}
 \le e^{-K_0\Lambda}.
\]
This completes the induction. Choose $C_0$ large after $K_0$,
then $c_0$ small. The individual test at a scale with $e_i\le\sigma$
now rules out the putative cycle, proving Theorem~\ref{thm:garden-low}.
\hfill$\square$

\section{Constructing schedules for comparable rates}\label{sec:gu-band}

In a cyclic word containing every label,
let $\gamma_i$ be the largest distance between successive visits to
$i$, including the gap across the end of the word. For positive
rates $u_i$ we have
\[
 \max_i u_i\gamma_i\ \ge\ U,\qquad U=\sum_i u_i,
\]
since label $i$ occupies at least a fraction $1/\gamma_i$ of the word.
We construct a word close to this bound when the rates differ
by at most a factor of two.

\begin{theorem}\label{thm:gu-band}
Let $m\ge1$ be an integer. Given a nonempty list of at most $2m+2$
rates in $[1/(2m),1/m]$, put
\[
 r=m+2,\qquad L=\lceil\log_2 r\rceil,\qquad T=4m^2,\qquad
 b_i=\lceil Tu_i\rceil .
\]
There is a cyclic word of length $A$ with
\begin{equation}\label{eq:gu-band}
 A\le TU+O(mL^3),\qquad
 \gamma_i\le A/b_i+O(L^2),\qquad
 u_i\gamma_i\le U+O(L^3/m).
\end{equation}
The constants are absolute. Given $m$ and the integers $b_i$, the
word can be constructed deterministically in time polynomial in $m$.
\end{theorem}

For integer deadlines $p_i\in[m,2m]$ with $\sum_i1/p_i\le1$, there
are at most $2m$ labels. Taking $u_i=1/p_i$ gives
$\gamma_i\le p_i+O(L^3)$. Thus adding the same $O(L^3)$ days to all
deadlines suffices. Section~\ref{sec:gu-fold} removes the lower
restriction on the rates.

\subsection{Visits on a circle}\label{sec:gu-cross}

\begin{figure}[!htb]
\centering
\begin{tikzpicture}[illustration]
  % A top mark starts one of four identical 60-tick parts.
  % All dots lie on the same circle. Only the text leaders fan out.
  \foreach \panel/\titletext in {0/Clustered starts,1/Staggered starts}{
    \begin{scope}[shift={(76*\panel,0)}]
      \node[paneltitle,anchor=base] at (0,-27.5) {\titletext};
      \draw[guide] (0,0) circle[radius=18.5mm];
      \foreach \t in {0,...,59}{
        \draw[guide] ({90-6*\t}:17.8mm) -- ({90-6*\t}:18.5mm);
      }
      \foreach \q in {0,...,3}{
        \fill[figBlue] ({90-90*\q}:18.5mm) circle[radius=.94mm];
        \node[text=figBlue] at ({90-90*\q}:15.1mm) {$\mathbf A$};
        \ifnum\panel=0
          \ifnum\q=3 \def\gap{1}\else\def\gap{5}\fi
        \else
          \def\gap{4}
        \fi
        \node[text=figBlue] at ({45-90*\q}:13.5mm) {$\gap$};
      }
      \draw[link] (153:5mm) arc (153:27:5mm);
      \node at (0,1.3) {gaps for $\mathbf A$};
      \foreach \k in {0,1,2}{
        \foreach \j/\letter in {0/B,1/C,2/D,3/E}{
          \pgfmathsetmacro{\anglevisit}{90-6*(20*\k+1+(1+4*\panel)*\j)}
          \pgfmathsetmacro{\anglelabel}{\anglevisit+(1-\panel)*(5*(1.5-\j)+5*(\k-1))}
          \draw[guide,shorten >=2mm] (\anglevisit:18.5mm) -- (\anglelabel:23.25mm);
          \fill[figInk] (\anglevisit:18.5mm) circle[radius=.55mm];
          \node at (\anglelabel:23.25mm) {$\letter$};
        }
      }
      \def\visitA{\textcolor{figBlue}{\mathbf A}}
      \ifnum\panel=0
        \node[anchor=base] at (0,29.8)
          {$\visitA\,BCDE\;\visitA\,BCDE\;\visitA\,BCDE\;\visitA\;(\visitA)$};
      \else
        \node[anchor=base] at (0,29.8)
          {$\visitA\,BCD\;\visitA\,EBC\;\visitA\,DEB\;\visitA\,CDE\;(\visitA)$};
      \fi
    \end{scope}
  }
\end{tikzpicture}%
\caption{Each ring shows one of four identical quarters of the unit
circle for $m=4$. Count clockwise from tick zero at the top. The label
$A$ recurs every 15 ticks and each other label every 20. Moving the
starts of $B,C,D,E$ from $1,2,3,4$ to $1,6,11,16$ makes the gaps for
$A$ in the word equal. The $A$ in parentheses starts the next quarter.}
\label{fig:circle}
\end{figure}
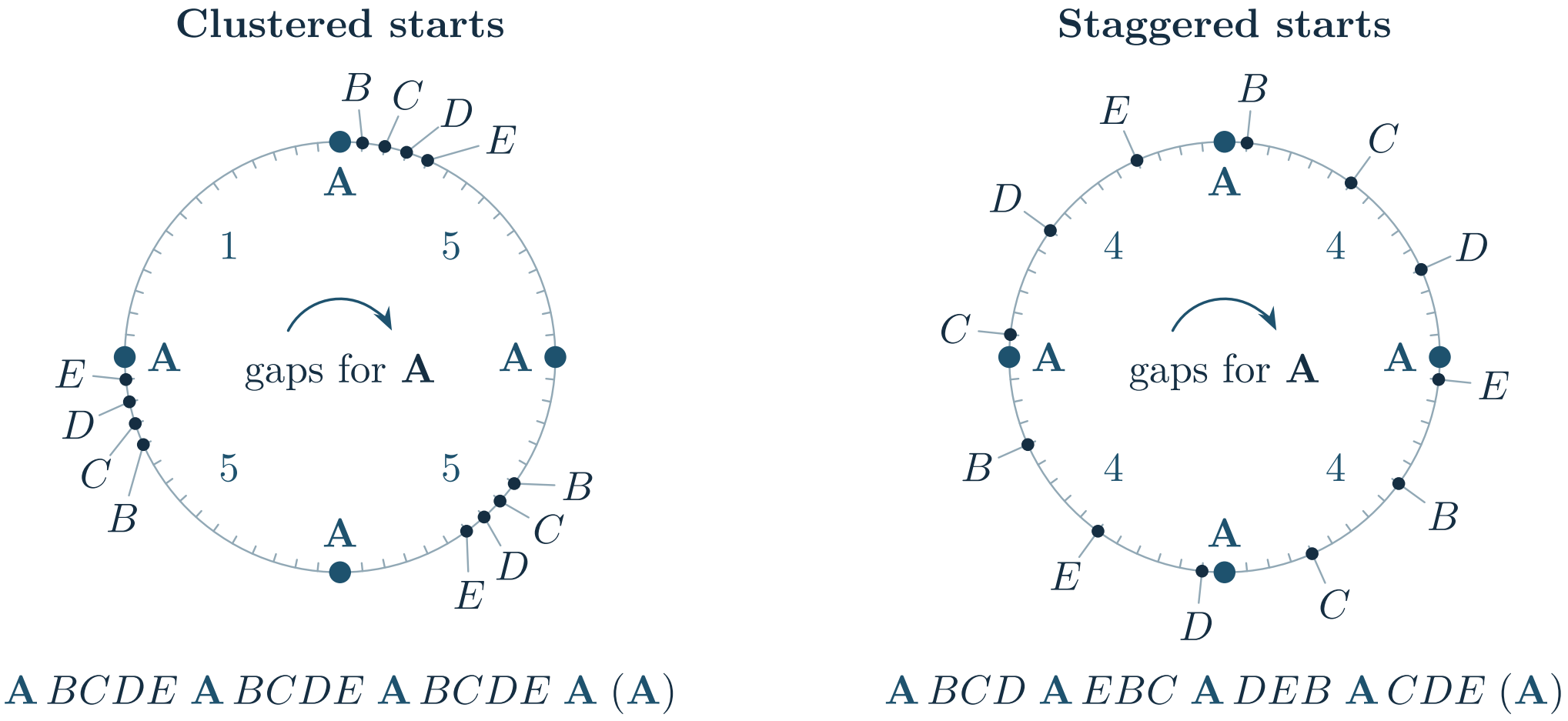

Consider one label with $4m$ equally spaced visits on a circle of
circumference one, and $m$ other labels with $3m$ equally spaced
visits each. Between two successive visits of the first label we can
place one visit of every other label by choosing their starting points.
In the ordered word this gives a gap of $m+1$, although the average
gap is only $1+3m/4$. Figure~\ref{fig:circle} compares two choices
of starting points for $m=4$.
We want the number of visits in each arc to be nearly proportional
to its length.

Give label $i$ an integer count $a_i\ge b_i$ and a continuous
one-periodic real phase $V_i(t)$. A visit occurs whenever the
counter $a_it+V_i(t)$ crosses an integer. We shall arrange that
each counter advances at speed at least $b_i$ and that, for some
constant $c$ and all $t\in\mathbb R$,
\begin{equation}\label{eq:gu-count}
 A=\sum_i a_i\le\sum_i b_i+O(mL^3),\qquad
 C(t):=\sum_i\lfloor a_it+V_i(t)\rfloor=At+c+O(L^2).
\end{equation}
\begin{samepage}
Order the crossings in $[0,1)$, breaking ties by label. Successive
crossings of $i$ on the repeated circle are at times $s<t$ with
$t-s\le1/b_i$. Their distance in the word is at most the number
of crossings in the \emph{closed} interval $[s,t]$, namely
$C(t)-C(s^-)\le A/b_i+O(L^2)$. This includes every possible tie
at either end. Since $\sum_i b_i\le TU+2m+2$ and $u_i/b_i\le1/T$,
\eqref{eq:gu-count} suffices for \eqref{eq:gu-band}.\par
\end{samepage}

The phases will have constant sum. The error in $C(t)$ then comes
from the sum of the functions
\[
 S(a_it+V_i(t)),\qquad S(y)=\lfloor y\rfloor-y+\tfrac12 .
\]
To see how one label can cancel a harmonic of another, suppose
that at a later stage we can subtract a function $G_j(-b_jt,t)$
from this error. For example, take
\[
 G_j(z,t)=c_0\cos\bigl(2\pi((ka_i-\ell b_j)t-\ell z)\bigr).
\]
At $z=-b_jt$ this gives $c_0\cos(2\pi ka_it)$. Yet at fixed $z$
its time derivative costs only $2\pi|c_0|\,|ka_i-\ell b_j|$ in
absolute value. Close frequencies allow a slowly varying correction
to cancel a rapidly varying error.

Section~\ref{sec:gu-mean} realizes this subtraction as the mean
effect of a change of phase. To preserve the speed of the counter
we must keep both derivatives of $G_j$ small. We first distribute
the low harmonics among many labels with nearby frequencies.
The high harmonics left over have small mean square.

\subsection{Dividing the corrections}\label{sec:gu-plan}

Sort by $b_i$ and pair neighbours permanently. The first member
of a pair can receive corrections. The second absorbs the opposite
change of phase, keeping their sum fixed. Set any singleton aside.
In a sequence of passes, some waiting pairs become \emph{sources}.
Both their labels receive their final phases and leave the waiting
list. Other pairs receive corrections and stay. All these decisions
about roles and weights precede the choice of phases.

Fix a small $\epsilon>0$ and then a large $D$. With $s$ paired
\emph{labels} still waiting, make a pass if $s\ge 10^4DL^2$. Set
\[
 F=2^{\lceil\log_2(DmL^2/s)\rceil},\qquad
 H=\lfloor m/(100F)\rfloor,\qquad c_i=F\lfloor b_i/F\rfloor .
\]
Here $1\le F\le m/1000$. With fewer labels we can afford a
larger count increase $F$ per label, since $sF=O_D(mL^2)$.
The cutoff $H$ then drops, keeping $s/H=O_D(L^2)$ for the
mean square estimate. The cells $[c_i,c_i+F)$ merge as $F$
increases. In this pass omit pairs crossing cell boundaries and
cells with fewer than $64L$ internal waiting pairs. At most one
pair crosses any boundary, so $O((m/F)L)$ labels are omitted.

For each eligible label put its harmonics $1\le k\le H$ in bins
\[
 B(i,k)=\bigl(K,\lfloor kc_i/(KF)\rfloor\bigr),
 \qquad K\le k<2K,\quad K\text{ a power of two}.
\]
There are $O((m/F)L)$ bins since $k/K<2$ and $c_i\le4m$.
As $c_i>KF$, a label occurs at most once in a bin. All the
labels in a cell use the same bins. We write $i\in B$ when the
harmonic is understood.

\stephead{Cell weights.}
A few labels could bear most of the cost in many different bins.
Initially give every eligible cell weight one. Write $\lambda_i$
for the weight of the cell containing $i$, and put
\[
 D_B=\sum_{i\in B}\lambda_i,\qquad
 w_i=\sum_{B\ni i}\frac{1}{\max(1,D_B)} .
\]
Halve a cell weight whenever $\lambda_iw_i>\epsilon/L$ there,
recomputing the sums. Each cell needs $O(L)$ halvings since $w_i\le H$.
Just after its last halving a changed product exceeds $\epsilon/(2L)$,
and later changes only increase it. But
$\sum_i\lambda_i w_i\le\#\{B\}$. Thus $O((m/F)L^2/\epsilon)$
labels have changed weight. Since $m/F\le s/(DL^2)$, at least
$s/2$ labels are eligible with weight one for large enough $D$.

Of $h$ internal waiting pairs in an eligible cell of weight $\lambda$,
send $q=\lfloor\lambda h/8\rfloor$ pairs as sources. Choose the
first members of $\lfloor h/8\rfloor$ other pairs as recipients.
Even counting only cells of weight one, at least $s/32$ labels
leave the waiting list in each pass. Hence there are $O(L)$
passes with an absolute constant.

In a bin $B$ with $S_B>0$ source harmonics we have $S_B\le D_B/8$
and $D_B\ge16$, since one contributing cell has $\lambda h\ge8$.
The recipients in $B$ carry weight at least $D_B/32$ by
$\lfloor h/8\rfloor\ge h/16$. Give recipient $j$ the fraction
$\alpha_{jB}$ of each source harmonic in $B$ proportional to its
weight among these recipients. Thus $\alpha_{jB}\le32\lambda_j/D_B$.
Over used bins containing this recipient,
\begin{equation}\label{eq:gu-shares}
 \sum_B\alpha_{jB}\lesssim\epsilon/L,\qquad
 \sum_B S_B\alpha_{jB}^2\lesssim\lambda_j\epsilon/L .
\end{equation}
Indeed, the two sums are $O(\lambda_jw_j)$ and
$O(\lambda_j^2w_j)$, respectively.

\stephead{Load across passes.}
For each pair, the cell weights must sum to $O(1)$ over the passes
in which it is chosen to receive corrections. Give each pair load
zero initially.
In every cell with $h$ internal waiting pairs maintain total load
at most $4h$, with at most half the loads positive. Merging cells
preserves both properties. A pair that becomes internal for the
first time has load zero, since its members were in different cells
in every earlier pass.

Send the $q$ heaviest pairs as sources. If the total load is positive,
they remove at least a fraction $2q/h$ of it. Take all remaining
pairs of positive load and add pairs of load zero until the set has
size $\lfloor(h-q)/2\rfloor$. Choose the first members of the lightest
$\lfloor h/8\rfloor$ pairs in this set as recipients.
Each chosen pair has load at most 16, since at least $h/4$ pairs in the set
have load at least that of the last chosen pair.
For $q>0$ add $\lambda$ to each chosen load. The total is now at most
\[
 4(h-2q)+\lambda h/8\le4(h-2q)+2q\le4(h-q).
\]
The number with positive load stays within the prescribed half,
and each load is at most 17. When $q=0$ we leave the loads unchanged.
The omitted weight is then less than $8/h\le1/(8L)$ per pass.
Since there are only $O(L)$ passes, these omissions add at most
$O(1)$ to the weight sum for any pair.

\stephead{Counts.}
On departure set $a_i=b_i+F$. Give the remaining pairs the last
width as well. If there was no pass, or for a singleton, take
$a_i=b_i$ and constant phases. Each pass costs at most
$sF=O_D(mL^2)$ extra crossings, and this also pays for the final
remainder up to a factor of two. This proves the first part of
\eqref{eq:gu-count}. For a source $(i,k)$ and recipient $(j,\ell)$
in one bin we have
\begin{equation}\label{eq:gu-near}
 \tfrac12\le\ell/k\le2,\qquad
 |ka_i-\ell b_j|\le5kF ,
\end{equation}
since $|kc_i-\ell c_j|<KF$, $a_i-c_i<2F$ and $b_j-c_j<F$.
The recipient's base count $b_j$ is fixed even if it leaves at a
larger width.

\subsection{How a phase cancels a harmonic}\label{sec:gu-mean}

Use grid times $t$ modulo one with step $d=r^{-20}$, and write
$\partial_d f(t)=(f(t+d)-f(t))/d$. At each grid time the first
member $j$ of a waiting pair stores a real trigonometric polynomial
$G_j(z,t)$ of period one and mean zero in $z$, initially zero.
At the end of a pass of width $F$ we shall ensure
\begin{equation}\label{eq:gu-safe}
 |G_{j,z}|\le1/4,\qquad |\partial_d G_j|\le F/32
 \quad\text{for all real $z$ and all grid times.}
\end{equation}

When the pair $j,h$ leaves at width $F$, choose two numbers
$x_j,x_h\in[0,1)$, the same at every time. Put
\begin{equation}\label{eq:gu-inverse}
 g_j(z,t)=G_j(z+Ft,t),\qquad
 V_j(t)+g_j(V_j(t),t)=x_j,\qquad V_h(t)=x_h+x_j-V_j(t).
\end{equation}
The left side of the middle equation has slope at least $3/4$
as a function of $V_j$. Use the unique real solution, without reducing
it modulo one. Since $F$ is an integer, both phases repeat after one
turn. By \eqref{eq:gu-safe} at the preceding width, which is at most
$F$, the change in $g_j$ at fixed $z$ over a time step is at most
$d(F/32+F/4)$. Hence
\begin{equation}\label{eq:gu-speed}
 |\partial_d V_j|=|\partial_d V_h|\le(4/3)(F/32+F/4)=3F/8.
\end{equation}
This includes the step across the end of the turn. Use
\eqref{eq:gu-inverse} at the last width for the remaining pairs.
For static labels use $V_i=x_i$.

\stephead{The mean at departure.}
With the incoming map fixed, let $\mathbb E_i$ average the fresh
inputs of the pair containing $i$ independently and uniformly on
$[0,1)$. For a singleton average its one input. We use this mean
even when the actual inputs are chosen deterministically. Modulo
one, $V_j$ has density $1+g_{j,z}$ by change of variables, and
$V_h$ is uniform conditional on $x_j$. Thus
\begin{equation}\label{eq:gu-mean}
 \mathbb E_j S(a_jt+V_j(t))=-g_j(-a_jt,t)=-G_j(-b_jt,t).
\end{equation}
Indeed, integration by parts against $g_{j,z}$ gives the negative
of $g_j$ at the unit jump of $S$ plus the integral of $g_j$, which
vanishes.
The shift $Ft$ removes exactly the extra $F$ crossings in $a_j$.
The partner and all static labels have mean zero for $S$.

Write $e(y)=\exp(2\pi\mathrm i y)$ and
$\mathcal C_i X=X-\mathbb E_i X$. At a source's departure use
the cutoff $H$ of its pass and split
\[
 S_H(y)=2\Re\sum_{k=1}^H\frac{e(ky)}{2\pi\mathrm i k},
 \qquad R_H=S-S_H .
\]
For each recipient $j$ add to $G_j$ the polynomial
\begin{equation}\label{eq:gu-update}
 P_j(z,t)=2\Re\!
 \sum_{\substack{B\ {\rm used}\\(j,\ell)\in B}}
 \ \sum_{\substack{(i,k)\in B\\ i\ {\rm source}}}
 \frac{\alpha_{jB}\,\mathcal C_i[e(kV_i(t))]}{2\pi\mathrm i k}
 e\bigl((ka_i-\ell b_j)t-\ell z\bigr).
\end{equation}
Every incoming map for a source is fixed before the pass starts.
The new polynomial has zero mean in $z$. At $z=-b_jt$ the last
factor becomes $e(ka_it)$. Since the fractions in each bin sum
to one, we have in each pass
\[
 \sum_{j\ {\rm receiving}} P_j(-b_jt,t)
 =\sum_{i\ {\rm leaving}}\mathcal C_i S_H(a_it+V_i(t)).
\]

When $j$ eventually leaves, \eqref{eq:gu-mean} subtracts precisely
its accumulated corrections. This also happens for recipients
in the remainder. Writing $y_i=a_it+V_i(t)$ and letting $\mathcal R$
contain the remaining labels and any singleton, we obtain
\begin{equation}\label{eq:gu-cancel}
 \sum_i S(y_i)=
 \sum_{i\notin\mathcal R}\mathcal C_i R_{H_i}(y_i)
 +\sum_{i\in\mathcal R}\mathcal C_i S(y_i),
\end{equation}
where $H_i$ is the cutoff at departure. The second sum is
$O_D(L^2)$ for every choice of inputs. This identity holds at
jumps too, since we subtracted only a finite Fourier sum.

\subsection{Controlling all the corrections at once}\label{sec:gu-tests}

There are two conditions left. The stored maps must satisfy
\eqref{eq:gu-safe} for the inverse at the next pass, and the first
sum in \eqref{eq:gu-cancel} must be $O(L^2)$ at every grid time.
Both are sums of contributions from source pairs. We use both signs
of the following tests.
\begin{itemize}
\item For every pass $v$ and every first member $j$ still waiting
after it, test the accumulated values
$G_{j,z}$ and $8\partial_dG_j/F_v$ at all grid times and at
$100r^5$ equally spaced $z$ in $[0,1)$, where $F_v$ is its width.
\item At each grid time test the sum of the centred source
remainders $\mathcal C_i R_{H_i}(y_i)$ over all passes, divided
by $C_1L^2$, with $C_1$ a large constant.
\end{itemize}
The plan fixes $O(r^{27})$ signed tests. Each map test for pass $v$
includes the corresponding increments through $v$ only. Sampling in
$z$ loses at most a factor of two. In fact for a trigonometric
polynomial $p$ of degree at most $r^2$, each coefficient is at
most $\|p\|_\infty$ in modulus, so
$\|p'\|_\infty\le 2\pi r^2(r^2+1)\|p\|_\infty$.
The distance from a maximum to a sample is at most $1/(200r^5)$.

\begin{lemma}\label{lem:gu-moments}
Set $\eta=2^{-20}$. For any one signed test let $X$ denote the
contribution of one source pair, with the continuous fresh inputs
of \eqref{eq:gu-inverse}. Through every prefix of the choices with
valid incoming maps \eqref{eq:gu-safe},
\begin{equation}\label{eq:gu-moments}
 \mathbb E X=0,\qquad |X|\le\eta/L,\qquad
 \sum_{\rm pairs}\mathbb E X^2\le\eta/L .
\end{equation}
Each expectation uses the maps actually present at the start of
that pair's pass.
\end{lemma}

\begin{proof}
Centring gives the mean. For a map test, fix one pass of width
$F\le F_v$ and a recipient $j$. Before centring, one term of
$P_{j,z}$ has size $O(\alpha_{jB})$ by $\ell/k\le2$. The same
holds for $\partial_d P_j/F$. To see the square estimate as well,
interpolate the phase linearly along the time step, unwrapping
time at the seam. The difference quotient is the average derivative
along this segment. After dividing by $F$, the multiplier of the
oscillating term apart from $\alpha_{jB}$ and the real part is
\[
 \frac{ka_i-\ell b_j}{kF}+\frac{\partial_d V_i}{F}.
\]
The first term is bounded by \eqref{eq:gu-near}. The second depends
on the input but is common to all $k$ of $i$, and is bounded by
\eqref{eq:gu-speed}. Split the two sums and bound this common
factor \emph{before} integrating their squares.

At each point along the segment the first phase has derivative
in $[4/5,4/3]$ in its input, by the inverse formula at both ends.
It increases by one as that input increases by one, so its density
modulo one is at most $5/4$. The partner is still conditionally
uniform. For a fixed $i$ the harmonics $k$ reaching $j$ are distinct.
Integration with the density bound and orthogonality therefore
costs at most a constant times $\sum_k\alpha_{j,B(i,k)}^2$ for
that label, summing over the terms reaching $j$. Jensen's inequality
for the segment, centring, and bounding the square of a pair by
twice the sum of squares cost at most a constant factor.

By \eqref{eq:gu-shares} the absolute sum for one pair is
$O(\epsilon/L)$, and the sum of second moments for that pass is
\[
 O\left(\sum_B S_B\alpha_{jB}^2\right)=O(\lambda_j\epsilon/L).
\]
The factor $8F/F_v$ is at most eight. By the load bound, the weights
of $j$ sum to $O(1)$ over the passes in which it receives corrections.
Choose $\epsilon$ sufficiently small and then $D$ sufficiently large.

For the other test, $\|R_H\|_\infty=O(L)$ by absolute summation,
even at jumps. The Fourier coefficients of $S$ at nonzero $k$ are
$1/(2\pi\mathrm i k)$ by integration by parts. Parseval gives
$\int_0^1 R_H^2=O(1/H)$. By the same density bound the sum of pair
variances before scaling is $O(s/H)=O_D(L^2)$ in one pass, since
$H\asymp m/F$. The total is $O_D(L^3)$. Division by $C_1L^2$
gives both bounds in \eqref{eq:gu-moments} for large enough $C_1$.
All the sums of second moments bound partial sums as well.
\end{proof}

\subsection{Choosing the inputs}\label{sec:gu-choice}

For one signed test write $Y$ for the contribution of the current
pair and a bar for the average over its available inputs. In the
continuous case $Y=X$ and the bar is $\mathbb E$. The finite
choice below allows small errors. With $\theta=4096L$ we need
\begin{equation}\label{eq:gu-budget}
 |\theta Y|\le\tfrac12,\qquad
 \sum_{\rm pairs}\bigl(\theta|\overline Y|
             +\theta^2\overline{Y^2}\bigr)\le\theta/128
\end{equation}
through every prefix for each signed test. Lemma~\ref{lem:gu-moments}
gives this with room to spare since $\theta^2\eta/L=\theta/256$.

Start each signed test with weight $r^{-60}$. At a source pair
multiply each weight by
\[
 \frac{1+\theta Y+\theta^2Y^2}
      {1+\theta\overline Y+\theta^2\overline{Y^2}} .
\]
Choose inputs that do not increase the sum of weights. This is
possible since each multiplier averages to one. The sum starts
below one for large $m$. For $|z|\le1/2$, Taylor's formula gives
$1+z+z^2\ge\exp z$. The sum of log denominators is at most
$\theta/128$ by \eqref{eq:gu-budget}. If a signed sum reached
$1/32$, its log weight would therefore be at least
\[
 -60\log r+\theta/32-\theta/128=-60\log r+96L>0,
\]
which is impossible.

For continuous inputs this proves \eqref{eq:gu-safe} inductively.
All sources of a pass use maps certified at its start, and at its
end both signs of each sampled map test have sum below $1/32$.
The factor two for spatial sampling leaves both bounds in
\eqref{eq:gu-safe}. The other tests and \eqref{eq:gu-cancel} give
\eqref{eq:gu-count} at grid times, with $c=\sum_i(x_i-1/2)$
because the pair sums are constant. The remaining pairs may use
zero inputs, still solving \eqref{eq:gu-inverse}.

Interpolate the real phases linearly. By \eqref{eq:gu-speed} each
counter has speed at least $b_i+F-3F/8\ge b_i$ on moving pairs,
and $b_i$ on static labels. Monotonicity extends the count bound
from the grid to all times at additional cost $Ad=O(m^2d)=o(1)$.
This proves existence for large $m$. A rotation covers bounded $m$.

\subsection{Finite choices and exact crossings}\label{sec:gu-finite}

For fixed incoming maps the only discontinuities of the
unrounded test contributions come from floors. Even a small
phase error can change a floor by one. We estimate how often
rounding changes a floor and evaluate the floors of the chosen phases exactly.

\stephead{Available inputs.}
Set $Q=2^{160L}$. For a source pair try all $Q^2$ pairs of
multiples of $1/Q$ in $[0,1)$, using each pair of inputs at
every grid time. The incoming maps now have stored rational
coefficients (real and imaginary parts), exact conjugate symmetry
and zero constant term. At each time solve the middle equation of
\eqref{eq:gu-inverse} to within $10/Q$ in $V_j$ by bisection on
$[-2,3]$. Indeed $|g_j|\le1/4$ by zero mean and the derivative
bound. Evaluate the residual to within $1/Q$. Stop if its computed
modulus is at most $2/Q$, since the slope is at least $3/4$.
Otherwise its sign is reliable. After $160L+5$ steps the bracket
alone suffices. Set the partner phase by exact subtraction.
Use these rational phases unchanged in floors, corrections and
the final word.

Two different averages occur here. In \eqref{eq:gu-update} and
\eqref{eq:gu-cancel}, $\mathbb E_i$ is still the continuous
mean for the exact inverse of the \emph{stored} incoming map.
For example, the finite counterpart of $\mathcal C_i f(y_i)$
in \eqref{eq:gu-cancel} is
\[
 \widetilde{\mathcal C}_i f
   = f(\widetilde y_i)-\mathbb E_i f(y_i),
 \qquad \widetilde y_i=a_it+\widetilde V_i(t),
\]
where $\widetilde V_i$ is the chosen rational phase. We can
compute the mean without integration. Besides \eqref{eq:gu-mean},
the density $1+g_{j,z}$ gives, for $k>0$,
\[
 \mathbb E_j e(kV_j(t))=-2\pi\mathrm i k\,\widehat g_j(-k,t),
 \qquad
 \widehat g_j(\ell,t)=e(\ell Ft)\widehat G_j(\ell,t),
\]
where the hats denote Fourier coefficients in $z$ with negative
exponent in the integral. The partner means for these characters
are zero. Subtract the mean of $S_H$ from that of $S$ for the tail.
Only the bars in the weight update use the uniform average over the
$Q^2$ choices. Compute these averages exactly on the rational test
contributions $Y$ described next.

\stephead{Accuracy.}
For each trial input evaluate every signed contribution to within
$10/Q$ of its formula on the rational phases, returning a multiple
of $1/Q$. After each pass store each updated map coefficient to
the same accuracy, maintaining conjugate symmetry and zero mean.
All floors are rational comparisons. For the smooth terms reduce
rational arguments modulo one and use Taylor series on a bounded
interval. For instance, obtain $\pi$ from
$\pi/4=4\arctan(1/5)-\arctan(1/239)$. On bounded arguments $O(L)$ terms
suffice for the indicated precision. Even allowing a fixed factor
of error amplification per step costs only $O(L)$ guard bits,
since a constant raised to $O(L)$ is polynomial in $r$. Outside
these elementary function evaluations, the formulas between
roundings use polynomially many summands, bounded product depth
and polynomially bounded factors. Indeed the stored input maps have
modulus at most $1/4$, all frequency indices in $z$ are at most
$r^2$, and the time difference costs at most $2r^{20}$.
Thus $O(L)$ bits after the point including guard bits suffice.
An interval enclosure narrower than $1/Q$ permits rounding to
the required tolerance even at a rounding tie.

Couple two fresh continuous inputs to the left endpoints of their
grid intervals of length $1/Q$. This gives the uniform finite
distribution. The inverse slope bound and bisection error change
each phase by at most $30/Q$, including the partner. The continuous
means are unchanged under this comparison. Away from a changed
floor the resulting error in one signed contribution is
$O(r^{36}/Q)$. Indeed there are at most $2r^3$ source harmonics,
each exponential changes by $O(r^2/Q)$, and the derivative or
scaled time difference costs at most $O(r^{20})$.
A floor can change only if the counter with continuous inputs
lies within $30/Q$ of an integer. By the density bound, over both labels and all grid
times this has probability $O(r^{20}/Q)$. Even there the
pointwise harmonic bound for $R_H$ still applies.

Consequently, by Lemma~\ref{lem:gu-moments}, for all large $m$,
\[
 |Y|\le2\eta/L,\qquad |\overline Y|=O(r^{-8}),\qquad
 \sum_{\rm pairs}\overline{Y^2}\le\eta/L+O(r^{-7}).
\]
The last bound sums over at most $2r$ pairs. The same large $C_1$
as in the lemma suffices at jumps. This proves \eqref{eq:gu-budget}.
Minimize the new total weight by exact rational comparisons.

\stephead{Recovering the count.}
Test rounding costs $O(r/Q)$. Over $O(L)$ passes, rounding $O(r^2)$
coefficients per pass to within $10/Q$ costs $O(Lr^{26}/Q)$ after
differentiation or differencing. Errors add since updates use the
stored maps. Thus the sampled bound $1/32+o(1)$ gives
\eqref{eq:gu-safe} inductively.

For the remaining pairs, use the same inverse with zero inputs. Let $E_j$
be the stored $G_j$ minus the sum of its updates \eqref{eq:gu-update}.
The shares of each harmonic still sum to one, so \eqref{eq:gu-mean} gives the finite
form of \eqref{eq:gu-cancel},
\[
 \sum_i S(\widetilde y_i)=
 \sum_{i\notin\mathcal R}\widetilde{\mathcal C}_i R_{H_i}
 +\sum_{i\in\mathcal R}\widetilde{\mathcal C}_i S
 -\sum_j E_j(-b_jt,t).
\]
The last sum, over recipients, is $O(Lr^3/Q)$. The sum of centred
tails differs from its rescaled test value by $O(C_1L^2r/Q)$.
Pair sums remain exact. The extra speed error in \eqref{eq:gu-speed}
is at most $20r^{20}/Q$, less than the spare $5F/8$ for large $m$.
Hence \eqref{eq:gu-count} holds on the entire circle as before.

\begin{proof}[Conclusion of the proof of Theorem~\ref{thm:gu-band}]
The construction can run without knowing the absolute constants
or the threshold for $m$. Try all integer values of
$1/\epsilon,D,C_1$ from 1 to $r$. Keep a rotation of all labels
as another candidate. For each trial require progress by at least
one pair per active pass, $1\le F\le m$, $1\le H\le r^2$ and
well-defined shares. At every pass end check both kinds of sampled
map values, rejecting if the computed modulus plus a certified
error of $1/Q$ exceeds $1/10$. The factor two for sampling ensures
\eqref{eq:gu-safe} on every continuing trial. Check the speed of
each linear segment against $b_i$ exactly, including the last
segment of the turn. All checks succeed for a fixed good triple
once $m$ is large enough.

List integer crossings of the rational linear segments, including
each left endpoint and excluding each right endpoint. Sort by
rational time and then by label. The $a_i\le5m$ crossings of each
label give $O(m^2)$ events in total. Check the cyclic gaps and
select a candidate minimizing
\[
 \max\left\{
 \frac{A-\sum_i b_i}{mL^3},\
 \max_i\frac{\gamma_i-A/b_i}{L^2}
 \right\}.
\]
The good trial bounds this score by an absolute constant for
large $m$, and the rotation does so for bounded $m$. The two
terms give exactly the estimates needed in
Section~\ref{sec:gu-cross}.

Even discarded trials take polynomial bit time in $m$. There are
$O(r)$ passes at most, and each cell needs $O(L)$ halvings since
$w_i\le r^2$ and $1/\epsilon\le r$. Loads are dyadic and the
sums of reciprocals in the weight tests have polynomial bit length.
The sampled checks bound the next incoming coefficients and
ensure stable bisection. The number of tests is polynomial, and
$Q^2\le(2r)^{320}$. Every weight is a product of $O(r)$ positive
rational factors of polynomial bit length. Even multiplying the
denominators across all tests for an exact comparison uses only
polynomially many bits. The degree of this time bound is large.
\end{proof}

\section{Arbitrary rates and a periodic trimming schedule}\label{sec:gu-fold}

Fix an integer $m\ge1$. If positive rates $r_i\le1/m$ sum to
$D_0\le1$, some cyclic word satisfies
\begin{equation}\label{eq:gu-general}
 \max_i r_i\gamma_i\le D_0+O\bigl(\log^3(2m)/m\bigr).
\end{equation}
Fold the rates as in Section~\ref{sec:recover}. The calculation
there gives roots with rates in $[1/(2m),1/m]$ and total
$U\le D_0+1/m$. Thus there are at most $2mU\le2m+2$ roots.
Apply Theorem~\ref{thm:gu-band} to the roots. Splitting them
preserves the weighted gap bound, proving \eqref{eq:gu-general}.
For all large $m$ and a suitable absolute $C$, a total at most
$1-C\log^3(2m)/m$ therefore gives $\gamma_i\le1/r_i$ for every $i$,
which suffices for all real quotas by Section~\ref{sec:recover}.

\subsection{Bounding the period of the trimming schedule}\label{sec:gu-garden}

Put $N=H/h_{\max}$ for the growth rates of
Section~\ref{sec:quantities}.
The gap estimate alone gives little control over the length of
the schedule. Take $m=2$ and use the reciprocals of the
deadlines in the example of Holte et al.\ \cite[p.~695]{holte} as growth shares,
$2^{-1},2^{-2},\ldots,2^{-q},2^{-q}$ with $q\ge3$. The two
smallest combine to $2^{-(q-1)}$, which now has a twin. Continuing
leaves rates $1/2,1/4,1/4$. The deepest leaf has depth $q-2$,
so the splitting rule of Section~\ref{sec:recover} repeats the root word $2^{q-2}$ times
for just $q+1$ labels. A small increase in the total growth
lets us bound the number of copies by $2n$ instead.

\begin{theorem}\label{thm:gu-garden}
For $n\ge1$ positive rational increments, a deterministic algorithm
constructs a schedule of period $O(nN^2)$ in polynomial bit time.
Its cost $Z$ satisfies
\[
 \frac{Z}{\mathrm{OPT}}\le\frac ZH
 \le 1+O\left(\frac{\log^3(2N)}{N}\right)
 =1+o(N^{-1/2})\qquad(N\to\infty).
\]
The algorithm stores one period in a table. Reading the next cut
takes a constant number of operations on words of $O(\log(2n))$ bits.
\end{theorem}

\begin{proof}
To bound the depth, round up before combining rates. Put
\[
 v_i=\frac{\lceil nh_i/h_{\max}\rceil}{n},\qquad
 N'=\sum_i v_i,\qquad g_i=v_i/N',\qquad m=\lfloor N'\rfloor .
\]
We have $0\le v_i-h_i/h_{\max}<1/n$ and $1/n\le v_i\le1$.
Thus $N\le N'<N+1$, $1\le m\le n$, and
$1/(nN')\le g_i\le1/m$. The $g_i$ sum to one.
Use the construction of \eqref{eq:gu-general} for these rates.
For a leaf $i$ at depth $h$ below root $j$,
\[
 2^h g_i\le u_j\le1/m,\qquad
 2^h\le nN'/m\le2n .
\]
The root word has length $O(m^2)$, so the repeated and split
word has length $O(nN^2)$. As $h_i\le h_{\max} v_i$,
\[
 \frac ZH=\max_i\frac{h_i\gamma_i}{H}
 \le\frac{N'}N\max_i g_i\gamma_i
 \le(1+1/N)\left(1+O\left(\frac{\log^3(2m)}m\right)\right).
\]
Since $m=N+O(1)$, this gives the stated bound.

We compute the ceilings by exact rational comparisons. The rounded
numerators are at most $n$ and sum to at most $n^2$. Folding the
rates and computing the base counts require only rationals of
polynomial bit length. Since $m\le n$, we can construct the word of
Theorem~\ref{thm:gu-band} and expand it into a table in polynomial
bit time. As $N\le n$, a table index needs only $O(\log(2n))$ bits.
Each cut takes one lookup and a cyclic increment of the index.
\end{proof}

For real increments, find $h_{\max}$ by comparison and each ceiling
$\lceil nh_i/h_{\max}\rceil$ by comparing $nh_i$ with $jh_{\max}$
for $1\le j\le n$. All subsequent arithmetic is rational.

\subsection{Optimal height and open questions}
For $m=\lfloor 1/x\rfloor$, monotonicity and $G\ge1$ give
\[
 m\bigl(G(1/(m+1))-1\bigr)\le\frac{G(x)-1}{x}
 \le(m+1)\bigl(G(1/m)-1\bigr).
\]
Since $m\sim1/x$ as $x\to0$, Theorem~\ref{thm:main} gives
\[
 \frac{\log(1/x)}{(\log\log\log(1/x))^2}\ll
 \frac{G(x)-1}{x}\ll(\log(1/x))^3 .
\]

Is $J(m)$ of order $\log m$? By Theorem~\ref{thm:main}, this
would be equivalent to $1-P_m$ having order $(\log m)/m$.

For trimming, taking $W=m$ in Theorem~\ref{thm:garden-low} and
applying Lemma~\ref{lem:height} makes $(\mathrm{OPT}-H)/h_{\max}$
arbitrarily large. This rules out a uniform cost bound $H+O(h_{\max})$
even with unlimited computation. It leaves open whether a polynomial-time
algorithm can achieve the ratio $1+O(h_{\max}/H)$ asked for in
\cite[Section~7]{bgt}. Since $\mathrm{OPT}/H\to1$ as $h_{\max}/H\to0$,
this amounts to achieving cost $\mathrm{OPT}+O(h_{\max})$.

\clearpage
\begingroup\raggedright
\noindent\textbf{Acknowledgements.}\enspace
I thank Grzegorz Gutowski for the many ideas and examples
\mbox{we have exchanged.}

\par\smallskip\noindent\textbf{Use of AI tools.}\enspace
ChatGPT and Codex were used to develop and review the mathematical
arguments, check the references and prepare this manuscript.

\par\smallskip\noindent\textbf{License.}\enspace
\textcopyright~2026 Fabian Fetik. This article is licensed under
\href{https://creativecommons.org/licenses/by/4.0/}{CC BY 4.0}.
\par\endgroup

\end{document}